\documentclass[twocolumn]{aastex63}

\usepackage[utf8]{inputenc}
\usepackage{natbib}
\usepackage{graphicx}
\usepackage{amsmath}
\usepackage{booktabs}
\usepackage{longtable}
\usepackage{xspace}
\usepackage{hyperref}
\usepackage[T1]{fontenc}
\usepackage{lipsum}
\usepackage{comment}
\usepackage{xcolor}
\usepackage{enumitem}
\usepackage{multirow}
\usepackage{IEEEtrantools}
\usepackage{rotating}
\usepackage{wrapfig}
\usepackage{xspace}
\usepackage{makecell}
\usepackage{etoolbox}

\newcommand{\vsin}{\ensuremath{v\sin i}\xspace}

\newcommand{\kms}{km s$^{-1}$}
\newcommand{\ms}{m s$^{-1}$}
\newcommand{\rearth}{$R_{\oplus}$}
\newcommand{\mearth}{$M_{\oplus}$}
\newcommand{\tess}{TESS}

\begin{document}

\title{The Hot Neptune Initiative (HONEI) V: \\ Three Hot Neptune Systems with Imaged Stellar Companions}


\author[0000-0001-8342-7736]{Jack Lubin}
\affiliation{The Observatories of the Carnegie Institution for Science, 813 Santa Barbara Street, Pasadena, CA 91101, USA}

\author[0000-0003-2527-1475]{Shreyas Vissapragada}
\affiliation{The Observatories of the Carnegie Institution for Science, 813 Santa Barbara Street, Pasadena, CA 91101, USA}

\author[0000-0001-7961-3907]{Samuel W. Yee}
\altaffiliation{51 Pegasi b Fellow}
\affiliation{Department of Physics \& Astronomy, University of California Los Angeles, Los Angeles, CA 90095, USA}

\author[0000-0001-9390-0988]{Luca Naponiello}
\affiliation{INAF -- Osservatorio Astrofisico di Torino, Via Osservatorio 20, 10025 Pino Torinese (TO), Italy}

\author[0000-0002-2662-3762]{Valentina D'Orazi}
\affiliation{Department of Physics, University of Rome ``Tor Vergata'', Via della Ricerca Scientifica 1, 00133 Roma, Italy}
\affiliation{INAF – Osservatorio Astronomico di Roma, Via Frascati 33, 00078, Monte Porzio Catone, Italy}

\author[0000-0002-6177-198X]{Aldo Stefano Bonomo}
\affiliation{INAF -- Osservatorio Astrofisico di Torino, Via Osservatorio 20, 10025 Pino Torinese (TO), Italy}

\author{Kevin B. Alton}
\affiliation{70 Summit Avenue, Cedar Knolls, NJ 07927}

\author[0000-0002-1892-2180]{Katia Biazzo}
\affiliation{INAF -- Osservatorio Astronomico di Roma, Via Frascati 33, 00078 Monte Porzio Catone (RM), Italy}


\author[0000-0002-5741-3047]{David~R.~Ciardi}
\affil{NASA Exoplanet Science Institute-Caltech/IPAC, Pasadena, CA 91125, USA}

\author[0000-0002-2361-5812]{Catherine A.~Clark}
\affil{NASA Exoplanet Science Institute-Caltech/IPAC, Pasadena, CA 91125, USA}

\author[0000-0001-6588-9574]{Karen A.\ Collins}
\affiliation{Center for Astrophysics \textbar \ Harvard \& Smithsonian, 60 Garden Street, Cambridge, MA 02138, USA}


\author[0000-0002-9332-2011]{Xavier Dumusque}
\affiliation{Observatoire Astronomique de l’Université de Genève, Chemin Pegasi 51, 1290 Versoix, Switzerland}

\author[0000-0002-0885-7215]{Mark~E.~Everett}
\affiliation{NSF NOIRLab, 950 N. Cherry Ave., Tucson, AZ 85719, USA}

\author[0000-0003-2192-5371]{Julian C.~van Eyken}
\affil{NASA Exoplanet Science Institute-Caltech/IPAC, Pasadena, CA 91125, USA}

\author[0000-0003-0551-6746]{Jerzy Fiołka}
\affiliation{Silesian University of Technology, Akademicka 16, 44-100 Gliwice, Poland}

\author[0000-0002-4272-4272]{A. F. Martínez Fiorenzano}
\affiliation{ Fundación Galileo Galilei - INAF, Rambla José Ana Fernandez Pérez 7, E-38712 Breña Baja, Tenerife, Spain}

\author[0000-0002-4909-5763]{Akihiko Fukui}
\affiliation{Komaba Institute for Science, The University of Tokyo, 3-8-1 Komaba, Meguro, Tokyo 153-8902, Japan}
\affiliation{Instituto de Astrofisica de Canarias (IAC), 38205 La Laguna, Tenerife, Spain}

\author[0000-0003-3504-5316]{Benjamin J. Fulton}
\affiliation{NASA Exoplanet Science Institute/Caltech-IPAC, California Institute of Technology, Pasadena, CA 91125, USA}

\author[0000-0001-9800-6248]{Elise Furlan}
\affiliation{NASA Exoplanet Science Institute, Caltech/IPAC, Mail Code 100-22, 1200 E. California Blvd., Pasadena, CA 91125, USA}

\author[0000-0002-8965-3969]{Steven Giacalone}
\affiliation{Caltech/IPAC-NASA Exoplanet Science Institute, 1200 E.\ California Blvd., MC 100-22, Pasadena, CA 91125, USA}

\author[0000-0002-5443-3640]{Eric Girardin}
\affiliation{Grand Pra Observatory, 1984 Les Hauderes, Switzerland}

\author[0000-0002-0619-7639]{Pere Guerra}
\affiliation{Observatori Astronòmic Albanyà, Camí de Bassegoda S/N, Albanyà 17733, Girona, Spain}

\author[0000-0001-8732-6166]{Joel D. Hartman}
\affil{Department of Astrophysical Sciences, Princeton University, NJ 08544, USA}

\author[0000-0001-8638-0320]{Andrew W.\ Howard}
\affil{Department of Astronomy, California Institute of Technology, Pasadena, CA 91125, USA}

\author[0000-0002-2532-2853]{Steve~B.~Howell}
\affil{NASA Ames Research Center, Moffett Field, CA 94035, USA}


\author[0000-0002-5375-4725]{Heather A. Knutson} 
\affiliation{Division of Geological and Planetary Sciences, California Institute of Technology, Pasadena, CA 91125, USA}

\author[0000-0001-9911-7388]{David W. Latham}
\affiliation{Center for Astrophysics \textbar \ Harvard \& Smithsonian, 60 Garden Street, Cambridge, MA 02138, USA}

\author{Jerome de Leon}
\affiliation{Komaba Institute for Science, The University of Tokyo, 3-8-1 Komaba, Meguro, Tokyo 153-8902, Japan}
\affiliation{Instituto de Astrofisica de Canarias (IAC), 38205 La Laguna, Tenerife, Spain}

\author[0000-0002-4881-3620]{John H. Livingston}
\affiliation{Astrobiology Center, 2-21-1 Osawa, Mitaka, Tokyo, 181-8588, Japan.}
\affiliation{National Astronomical Observatory of Japan, 2-21-1 Osawa, Mitaka,
Tokyo, 181-8588, Japan.}
\affiliation{Department of Astronomical Science, The Graduate University for
Advanced Studies, Japan.}

\author[0000-0003-3204-8183]{Mercedes L\'{o}pez-Morales} 
\affiliation{Space Telescope Science Institute, 3700 San Martin Drive, Baltimore, MD 21218, USA}

\author[0000-0001-7254-4363]{Annelies Mortier} 
\affiliation{School of Physics \& Astronomy, University of Birmingham, Edgbaston, Birmingham B15 2TT, UK}

\author[0000-0003-2527-1598]{Michael~B.~Lund}
\affil{NASA Exoplanet Science Institute-Caltech/IPAC, Pasadena, CA 91125, USA}

\author[0000-0002-9428-8732]{Luigi Mancini} 
\affiliation{Department of Physics, University of Rome ``Tor Vergata'', Via della Ricerca Scientifica 1, 00133 Roma, Italy}
\affiliation{INAF -- Osservatorio Astrofisico di Torino, Via Osservatorio 20, 10025 Pino Torinese (TO), Italy}

\author[0009-0003-1841-7381]{Francesca Manni} 
\affiliation{INAF -- Osservatorio Astrofisico di Torino, Via Osservatorio 20, 10025 Pino Torinese (TO), Italy}



\author[0000-0001-9087-1245]{Felipe Murgas}
\affiliation{Instituto de Astrof\'isica de Canarias (IAC), E-38205 La Laguna, Tenerife, Spain}
\affiliation{Departamento de Astrof\'isica, Universidad de La Laguna (ULL), E-38206 La Laguna, Tenerife, Spain}

\author[0000-0003-0571-2245]{Emma Nabbie}
\affiliation{Center for Astrophysics \textbar \ Harvard \& Smithsonian, 60 Garden Street, Cambridge, MA 02138, USA}

\author[0000-0001-8511-2981]{Norio Narita}
\affiliation{Komaba Institute for Science, The University of Tokyo, 3-8-1 Komaba, Meguro, Tokyo 153-8902, Japan}
\affiliation{Astrobiology Center, 2-21-1 Osawa, Mitaka, Tokyo 181-8588, Japan}
\affiliation{Instituto de Astrofisica de Canarias (IAC), 38205 La Laguna, Tenerife, Spain}


\author[0000-0002-9815-773X]{Francesco Pepe}
\affiliation{Département d’astronomie, Université de Genève, Chemin Pegasi 51, 1290 Versoic, Switzerland}




\author[0000-0003-3184-5228]{Adam Popowicz}
\affiliation{Silesian University of Technology, Akademicka 16, 44-100 Gliwice, Poland}

\author[0000-0003-1713-3208]{B. S. Safonov}
\affiliation{Sternberg Astronomical Institute of Lomonosov Moscow State University, Moscow, 119234 Russia}

\author[0000-0001-8227-1020]{Richard P. Schwarz}
\affiliation{Center for Astrophysics \textbar \ Harvard \& Smithsonian, 60 Garden Street, Cambridge, MA 02138, USA}

\author[0000-0003-1038-9702]{Nicholas~J.~Scott}
\affil{The CHARA Array of Georgia State University, Mount Wilson Observatory, Mount Wilson, CA 91023, USA}

\author[0000-0003-0996-6402]{Manu Stalport}
\affiliation{Space Sciences, Technologies and Astrophysics Research (STAR) Institute, Université de Liège, Allée du 6 Août 19C, 4000 Liège, Belgium}
\affiliation{Astrobiology Research Unit, Université de Liège, Allée du 6 Août 19C, 4000 Liège, Belgium}

\author{Monika Stangret}
\affiliation{INAF – Osservatorio Astronomico di Padova, Vicolo dell'Osservatorio 5, 35122, Padova, Italy}

\author[0000-0003-2163-1437]{Chris Stockdale}
\affiliation{Hazelwood Observatory, Australia}

\author[0009-0001-0867-9711]{Daisy A. Turner}
\affiliation{School of Physics \& Astronomy, University of Birmingham, Edgbaston, Birmingham B15 2TT, UK}



\author[0000-0002-4265-047X]{Joshua N. Winn}
\affiliation{Department of Astrophysical Sciences, Princeton University, 4 Ivy Lane, Princeton, NJ 08544, USA}


\author[0000-0001-6880-5356]{Tiziano Zingales}
\affiliation{Dipartimento di Fisica e Astronomia ``Galileo Galilei'', Universit\`a di Padova, Vicolo dell'Osservatorio 3, 35122 Padova, Italy}
\affiliation{INAF -- Osservatorio Astronomico di Padova, Vicolo dell'Osservatorio 5, 35122 Padova, Italy}


\begin{abstract}

Hot Neptune planets occupy a scarce but valuable portion of the exoplanet census. These intrinsically rare planets offer insights into the birth environments of close-in planets, as they are too massive to lose atmospheres to thermal escape, yet not massive enough to erase natal obliquity. Here, we announce the confirmation of three hot Neptunes: TOI-1264~A~b, TOI-1491~A~b, and TOI-1701~A~b. We measure each mass to within 20\% and characterize each system. TOI-1264~A~b and TOI-1701~A~b fall firmly within the Neptune desert while TOI-1491~A~b sits at its outer edge in period space. With these masses, each system becomes a valuable target for atmospheric investigations with JWST, which may help discern potential formation differences between the Neptunes and the Jovians. Most notably, all three systems contain an imaged, widely-separated stellar companion. We find some of the necessary conditions are met for these companions to be responsible for driving these planets from wide orbits to their current orbits via high-eccentricity migration. Gaia DR4 may soon reveal the stellar multiplicity rate of hot-Neptune hosts, helping us understand if high-eccentricity migration is the dominant mechanism for delivering Neptunes to hot orbits.
\end{abstract}

\section{Introduction}
\label{Intro}

Hot Neptunes, planets with 4\rearth\, $<$ $R_p$ $<$ 10\rearth\, and orbital periods $\lesssim$3 days, inhabit a sparse region of the radius-period diagram known as the Neptune desert, first identified by \citet{Szabo2011}. These planets are intrinsically rare, occurring at $\lesssim0.1\%$ around FGK stars. The boundaries of the desert evolve with both stellar type \citep{Mazeh2016, CastroG2024, Cui2026} and with insolation \citep{Kanodia2021, Petigura2022}. 

Despite their scarcity, hot Neptunes are valuable tracers of exoplanet formation. Compared to more massive hot Jupiters which might realign their star's obliquity through tidal interactions with their hosts \citep{Ogilvie2014, Albrecht2022}, the hot Neptunes are more likely to retain natal orbital information, like obliquity \citep{Winn2005}. Compared to their lower-mass sub-Neptune counterparts, hot Neptunes are also more likely to retain their atmospheres against thermal escape \citep{Owen2018}. This places the hot Neptunes in an advantageous position to perform comparative studies and discern formation and evolutionary pathways of exoplanets \citep{Petrovich2020}. 

Outside the desert, \citet{CastroG2024} found an enhancement in the occurrence of Neptunes between $\sim$3-6 day periods, the ``ridge'', beyond which a ``savanna'' of Neptunes \citep{Bourrier2023} occurs at a rate higher than the desert  but lower than the ridge. While these regions are primarily defined by occurrence rate changes, they may also represent populations with distinct characteristics. The desert planets are denser and are more strongly associated with high-metallicity host stars than ridge/savanna planets \citep{Armstrong2020, Naponiello2023, Vissapragada2025, Doyle2025}. However, the existence of the ridge has been challenged by \citet{Cui2026}, who argued instead for a smooth rise in occurrence rates with increasing period. Later, \citet{Castro26c} reported a recovery of the ridge in an independent and larger sample of planets identified from the TESS mission. Most recently, \citet{Cui2026c} showed that the perception of a ridge depends on the choice of modeling occurrence in linear or logarithmic period space. They advocated using an occurrence function in logarithmic period space, which does not feature a conspicuous ridge.

The presence or absence of a ridge has important implications for interpreting the possible connection between hot Neptunes and hot Jupiters. A ridge might have some correspondence with the $\sim$3-day peak in the period distribution of hot Jupiters \citep{Gaudi2005, Cumming2008, Ma2026} and therefore could indicate a similar dominant formation and migration mechanism for the two populations \citep{Dong2018}. In one hypothesis, these planets underwent high-eccentricity migration (HEM) spurred by a wide-orbiting massive companion \citep{Castro2026b, Zanazzi2026}. In this scenario, both classes of planets would be expected to circularize their orbits with minimum periods depending on their densities. The densest of these planets, which can achieve shorter circular periods without losing atmospheres or overflowing their Roche lobes, could occasionally populate the desert; the less dense Neptunes and Jovians would circularize at the slightly longer periods that comprise the pile-up/ridge. On the other hand, the densest of these planets might be the ones that specifically did lose their atmospheres, leaving behind the rocky cores stripped of their gaseous envelopes.

Meanwhile, the savanna Neptunes are thought to be delivered in a different way entirely. These planets appear to have distinct characteristics that are incompatible with the HEM delivery method of the desert/ridge planets. Primarily, they typically have lower densities $<1\,\mathrm{g/cm^3}$ \citep{Almenara2026}, and are very often found to be within compact multi-planet systems \citep{Thomas2026}. This suggests a cooler dynamical history, such as disk-driven migration or in situ formation that both preserve nearby companions, and points away from HEM. The planetary companion fraction for the savanna vs the desert Neptunes further mirrors the findings that the warm Jupiters have plentiful companions while the hot Jupiters are overwhelmingly lonely, albeit not as lonely as once thought \citep{Wu2023}. 

In this study, we focused on three Neptune candidates, TOI-1264~A~b, TOI-1491~A~b, and TOI-1701~A~b. These systems were targeted as part of the Hot Neptune Initiative (HONEI), which seeks to confirm candidate Neptunes in the desert/ridge from TESS transits. All three systems 
have directly imaged stellar companions. In HONEI I, TOI-5800~b, a $\sim$2.46 \rearth\, planet on a 2.62~d period, was found to have an eccentric orbit ($e\sim$0.3), and TOI-5817~b ($\sim$3.08 \rearth) was found to inhabit the savanna with a period of 15.6~d on a circular orbit \citep{Naponiello2025}. Next, in HONEI II, TOI-5795~b was found to inhabit the savanna (6.2~d) around a metal-poor host star \citep{Manni2025}. Then, in HONEI III, TOI-5646~b was found to have a low density compared to its desert neighbors (2.4~d period) and despite a metal-rich host \citep{Mancini2026}. Lastly, HONEI IV characterized TOI-4129~b, finding the planet at the outer edge of the desert in a young, $\sim$1.2 Gyr system \citep{Lakhanpal2026}. Now in HONEI V, we measure the planet masses of TOI-1264~A~b, TOI-1491~A~b, and TOI-1701~A~b to within 20\% and report their bulk densities. We contextualize the planets within the desert/ridge/savanna scheme, and explore the possibility of these planets being sent into their current locations through HEM driven by the observed stellar companions. 

This paper is organized as follows. In \S\ref{Observations} we describe the many different kinds of observations used to constrain these systems, including space- and ground-based photometry, precise radial velocities (RV), and high-contrast imaging. In \S\ref{Characterization} we describe the stellar and planetary properties in detail through our models. In \S\ref{Discussion} we explore the possible HEM channel of these systems as well as characterize potential future observations to further explore these systems. Lastly, we conclude in \S\ref{Conclusion}. 

\section{Observations}
\label{Observations}

\begin{figure*}[p]
\centering
\includegraphics[width=0.95\textwidth]{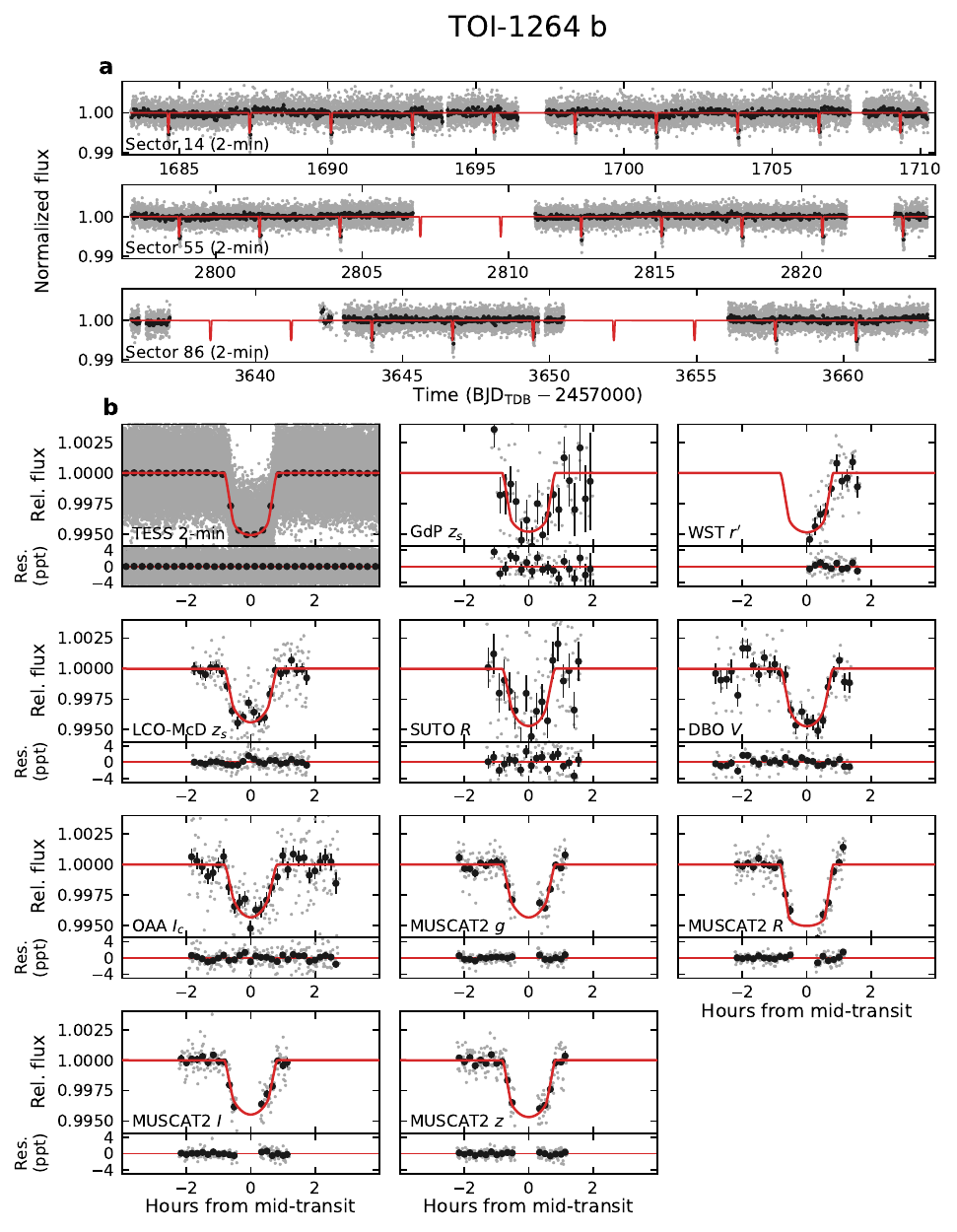}
\caption{\textbf{Panel a)}: Full TESS sector light curves for the first, middle, and last of TOI 1264~A's 37 sectors. All 37 sectors were used in our model. \textbf{Panel b)}: Phase folded light curves for all space- and ground-based photometry. For all panels our transit model is overlaid in red. Gray points show the unbinned data, while black points are binned to 30 minutes for the TESS 2 minute data, and to 10 minutes for all ground-based data.}
\label{toi1264_photometry}
\end{figure*}

\begin{figure*}[p]
\centering
\includegraphics[width=0.95\textwidth]{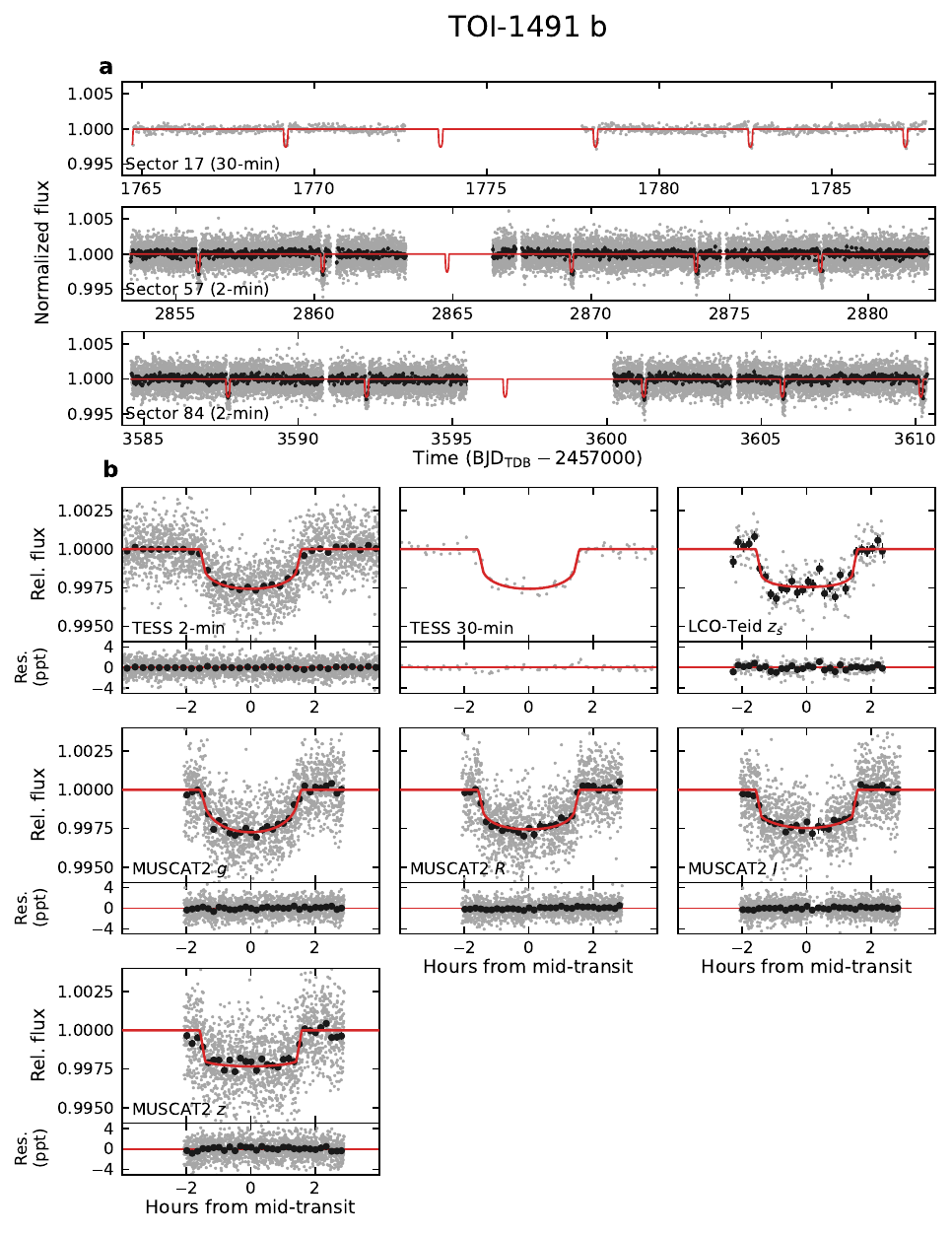}
\caption{\textbf{Panel a)}: Full TESS sector light curves for TOI 1491~A's three sectors. \textbf{Panel b)}: Phase folded light curves for all space- and ground-based photometry. For all panels our transit model is overlaid in red. Gray points are the unbinned data, while black points are binned to 30 minutes for the TESS 2 minute data, and to 10 minutes for all ground-based data.}
\label{toi1491_photometry}
\end{figure*}

\begin{figure*}[p]
\centering
\includegraphics[width=0.95\textwidth]{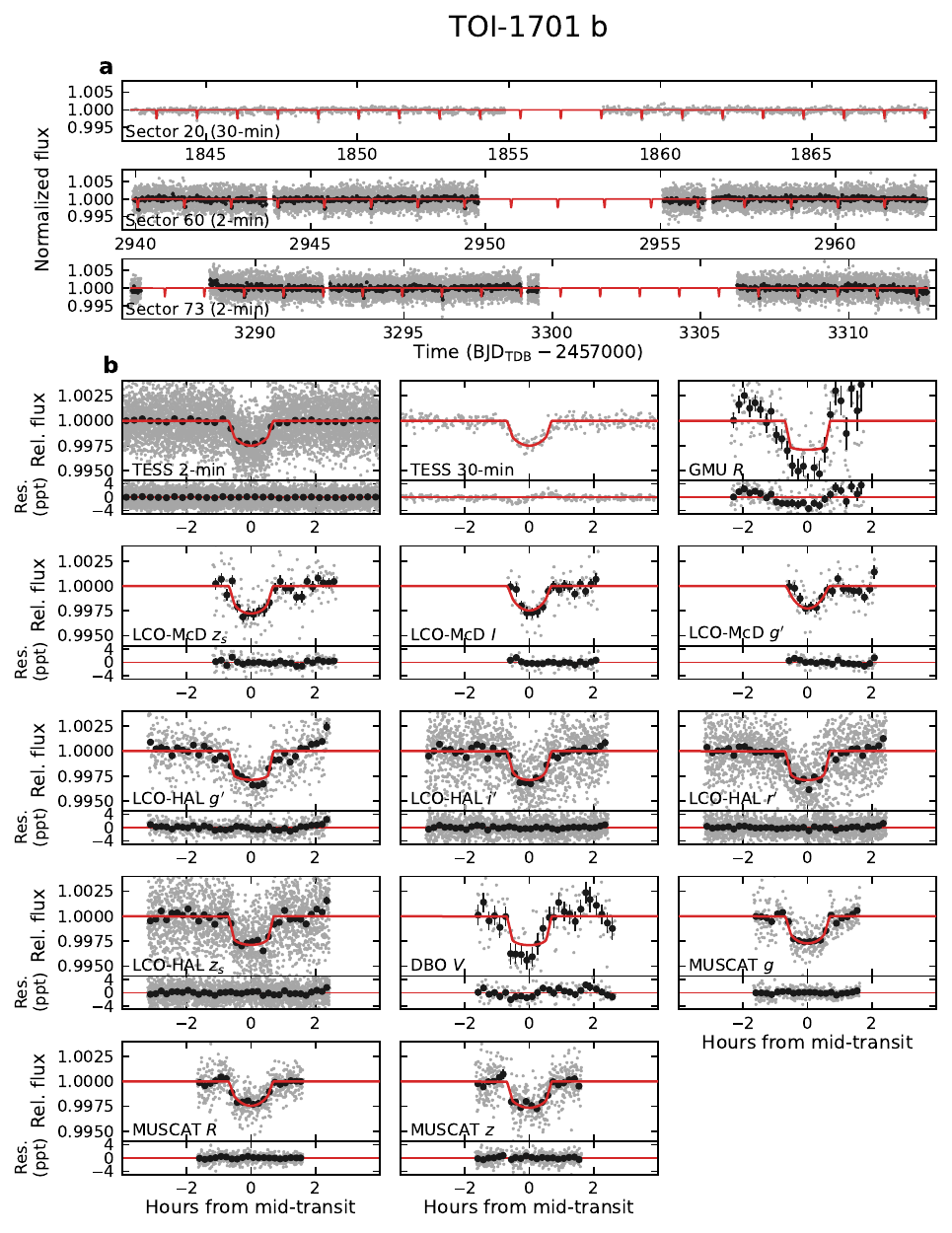}
\caption{\textbf{Panel a)}: Full TESS sector light curves for TOI 1701~A's three sectors. \textbf{Panel b)}: Phase folded light curves for all space- and ground-based photometry. For all panels our transit model is overlaid in red. Gray points are the unbinned data, while black points are binned to 30 minutes for the TESS 2 minute data, and to 10 minutes for all ground-based data.}
\label{toi1701_photometry}
\end{figure*}

Figures \ref{toi1264_photometry}, \ref{toi1491_photometry}, and \ref{toi1701_photometry} show the full TESS light curves, phase-folded light curves for each instrument, and transit models derived from our joint models (see \S\ref{Planet} below) for TOI-1264~A, TOI-1491~A, and TOI-1701~A, respectively.

\subsection{TESS}
\label{tess}

We obtained photometric time series observations from the \tess\, mission \citep{Ricker2015}. For each star, we downloaded all available SPOC PDCSAP \citep{Jenkins2016, Caldwell2020} time series data from the Mikulski Archive for Space Telescopes (MAST) using \texttt{lightkurve} \citep{Lightkurve}. The cadence of observations varies by sector, as noted below. We performed a small cleaning regimen of detrending, removing data with bad quality flags, and sigma clipping (5$\sigma$ above and 10$\sigma$ below) before normalizing the flux and stitching the sectors together. For TOI-1264, we confirmed that the PDCSAP fluxes are corrected for dilution from the companion by comparing the fluxes to available data from TESS-Gaia Light Curves \citep{Han2023} (up through Sector 55) finding good agreement in transit depths; however, the reported uncertainties do not account for the correction.

TOI-1264 was observed by \tess\, in 37 sectors spanning a 5.5 year baseline. All sectors have 120s cadence data. TOI-1491 was observed by \tess\, in three sectors: Sector 17 (Oct 2020, 30 minute cadence), Sector 57 (Oct 2022, 120s cadence) and Sector 84 (Oct 2024, 120s cadence). The total baseline spans 5 years. TOI-1701 was observed by \tess\, in three sectors: Sector 20 (Jan 2020, 30 minute cadence), Sector 60 (Jan 2023, 120s cadence) and Sector 73 (Dec 2023, 120s cadence). The total baseline spans nearly 4 years. 

\subsection{Ground-based Photometry}
\label{Photometry}
To support the confirmation of TOI-1264~A~b, TOI-1491~A~b, and TOI-1701~A~b, we incorporated full transits from ground-based photometry. We used the {\tt TESS Transit Finder}, which is a customized version of the {\tt Tapir} software package \citep{Jensen:2013}, to schedule our transit observations. 

\subsubsection{LCOGT}

We observed a full transit window of TOI-1264~A~b in Sloan $zs$ band on 2021 September 09 from the Las Cumbres Observatory Global Telescope \citep[LCOGT;][]{Brown:2013} 1.0\,m network node at McDonald Observatory near Fort Davis, Texas, United States (McD). We also observed a full transit window of TOI-1491~A~b in Sloan $zs$ band on 2023 November 15 from the LCOGT 1.0\,m network node at Teide Observatory on the island of Tenerife (Teide).

We observed a full transit of TOI-1701~A~b in Sloan $zs$ on 2020 October 6 from McD. Another full transit was observed in alternating Sloan $g'$ and $i'$ bands on 2020 November 3 from McD. We also observed a full transit of TOI-1701~A~b on 2022 November 24 simultaneously in Sloan $g'$, $r'$, $i'$, and Pan-STARRS $z$-short from the LCOGT 2\,m Faulkes Telescope North at Haleakala Observatory on Maui, Hawai'i. The 2\,m telescope is equipped with the MuSCAT3 multi-band imager \citep{Narita:2020}. 

LCOGT 1\,m network telescopes are equipped with  $4096\times4096$ SINISTRO cameras with an image scale of $0\farcs389$ per pixel, resulting in a $26\arcmin\times26\arcmin$ field of view (FOV).

All images were calibrated by the standard LCOGT {\tt BANZAI} pipeline \citep{McCully:2018} and differential photometric data were extracted using {\tt AstroImageJ} \citep{Collins:2017}. 

\subsubsection{SUTO}

We observed a full transit of TOI-1264~A~b in R band on 2022 May 16 from the Silesian University of Technology (SUTO) 0.3\,m telescope, which is located near Otivar, Spain. The telescope is equipped with a $4656\times3520$ pixel ASI ZWO 1600MM detector that has an image scale of 0.685\arcsec pixel$^{-1}$, resulting in a $53\arcmin\times42\arcmin$ FOV. The differential photometric data were extracted using {\tt AstroImageJ}.

\subsubsection{RCO}
We observed a full transit window of TOI-1264~A~b in Sloan $z'$ on 2019 October 26 from the Grand-Pra Observatory in Valais Sion, Switzerland. The 0.4\,m RCO telescope is equipped with a FLI 4710 detector with an image scale of $0.73$\arcsec pixel$^{-1}$, resulting in a $12.9\farcm\times12.55\farcm$ FOV. Data were extracted using {\tt AstroImageJ}.

\subsubsection{OAA}
We observed an ingress window of TOI-1264~A~b on 2021 July 29 in Johnson/Cousins $Ic$ from the Observatori Astron\`{o}mic Albany\`{a} (OAA) located in Albanyà, Girona, Spain. The 0.4\,m telescope is equipped with a Moravian G4-9000 camera that has an image scale of $1.44$\arcsec per $2\times2$ binned pixel resulting in a $36\arcmin\times36\arcmin$ FOV.

\subsubsection{DBO}
We observed a full transit window of TOI-1264~A~b in V-band on 2024 April 17 from the Desert Blooms Observatory (DBO) 0.4\,m telescope. We also observed a full transit of TOI-1701\,b in V-band on 2024 March 3. The 0.4\,m telescope is equipped with a ZWO ASI2600MM Pro camera having an image scale of $0.6$\arcsec per pixel. 

\subsubsection{GMU}
We observed a full transit window of TOI-1701~A~b in R-band on 2020 February 26 from the George Mason University (GMU) 0.8\,m telescope near Fairfax, Virginia. The telescope is equipped with a $4096\times4096$ SBIG-16803 camera having an image scale of $0.35$\arcsec per pixel, resulting in a $23\arcmin\times23\arcmin$ FOV. The images were calibrated and photometric data were extracted using {\tt AstroImageJ}.

\subsection{NAOJ-1.88m/MuSCAT}

MuSCAT is a multi-band simultaneous camera installed on the 188~cm telescope of the National Astronomical Observatory of Japan (NAOJ) in Okayama, Japan \citep{Narita2015}. It has three 1k CCDs each with 6.1$\arcmin \times $ 6.1$\arcmin$\, FOV, enabling simultaneous photometry in the $g$ (400–550 nm), $r$ (550–700~nm), and $z_s$ (820–920~nm) bands. We observed a full transit of TOI-1701~A~b on 2020 October 19 using MuSCAT with exposure times between 20 and 30~s.  The data reduction and differential photometry was performed using the pipeline described in \citet{Fukui2011}. We optimized both the aperture radii and the set of comparison stars by minimizing the dispersion of the resulting relative light curves.

\subsection{TCS-1.5m/MuSCAT2}

We observed a full transit of TOI-1491~A~b on 2023 December 03 and a (gapped) full transit of TOI-1264~A~b on 2021 June 04, respectively. The observations were nominally obtained in the $g'$, $r'$, $i'$, and $z_s$ bands using the MuSCAT2 \citep{Narita2019} instrument mounted on the 1.52\,m TCS telescope at Teide Observatory in the Canary Islands, Spain. MuSCAT2 enables simultaneous imaging in four photometric bands, each with a $1\mathrm{k}\times1\mathrm{k}$ CCD camera, pixel scale of $0\farcs44$\,pixel$^{-1}$ and a FOV of $7\farcm4 \times 7\farcm4$. Exposure times ranged from 5 to 10\,s depending on the band and observing conditions. Data reduction and aperture photometry were performed using the MuSCAT2 pipeline\footnote{https://github.com/hpparvi/MuSCAT2\_transit\_pipeline}, described in \citet{Parviainen2020}. The pipeline evaluates multiple combinations of comparison stars and aperture radii. Optimal light curves were selected through a global optimization procedure that fits a model including the five brightest comparison stars within the FOV and uncontaminated photometric apertures. The transit signal and baseline systematics were modeled simultaneously using a linear combination of covariates.

\begin{figure}[t!]
\centering
\includegraphics[width=0.9\columnwidth]{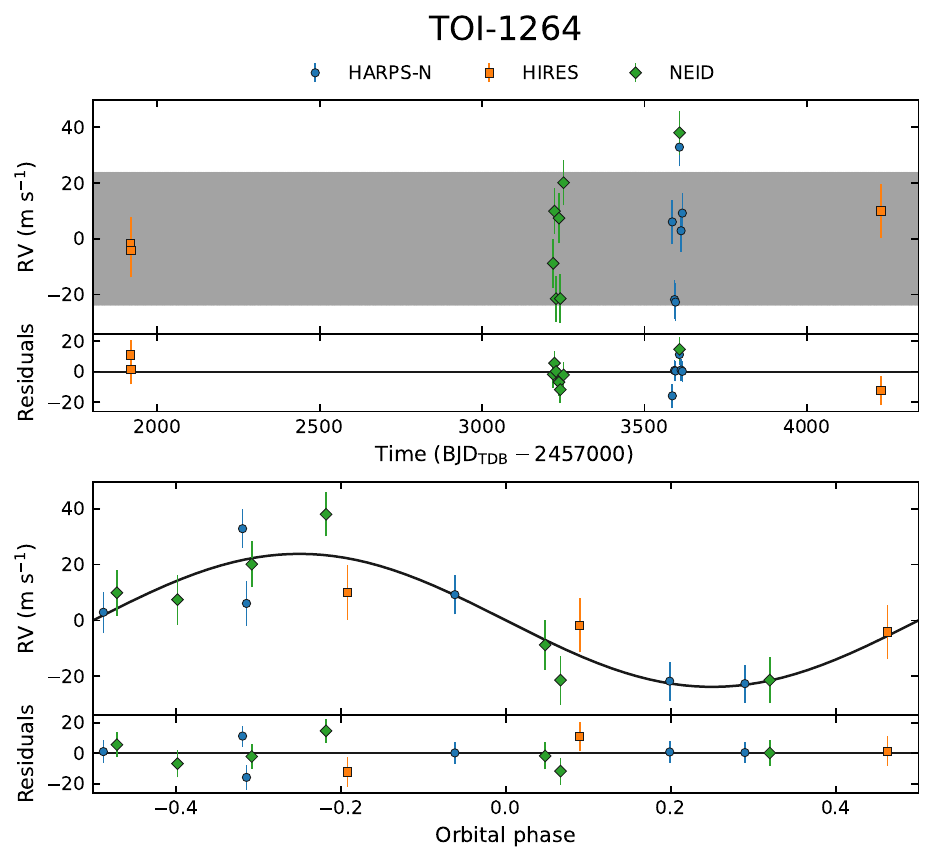}\\[0.4em]
\includegraphics[width=0.9\columnwidth]{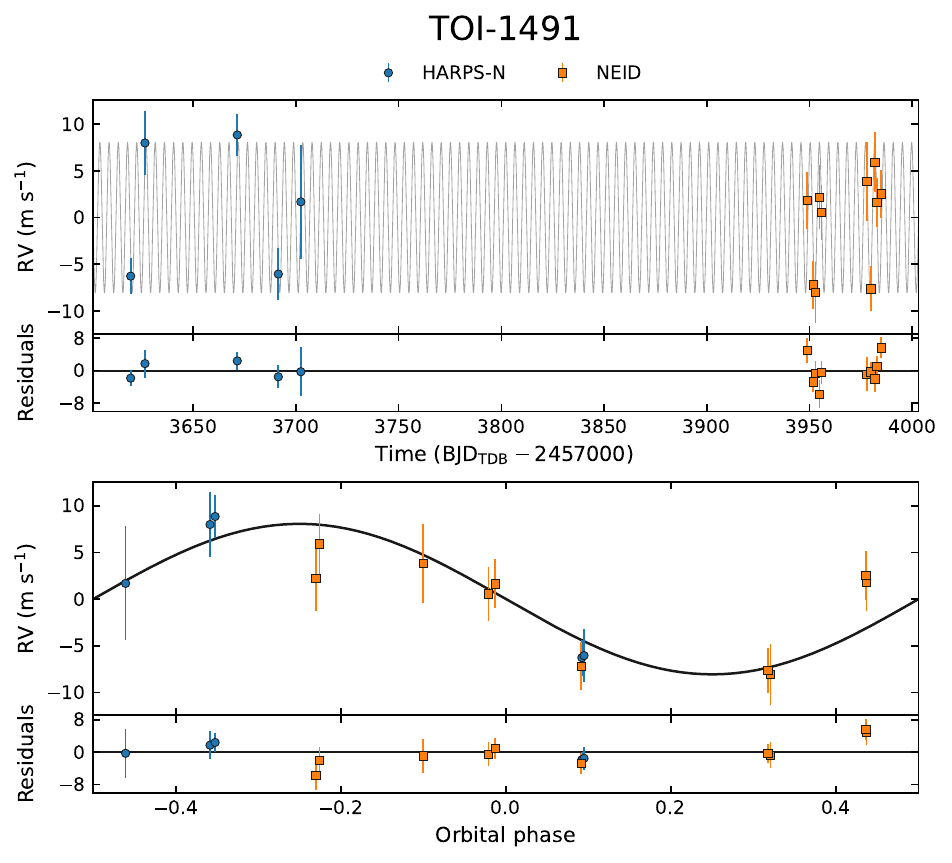}\\[0.4em]
\includegraphics[width=0.9\columnwidth]{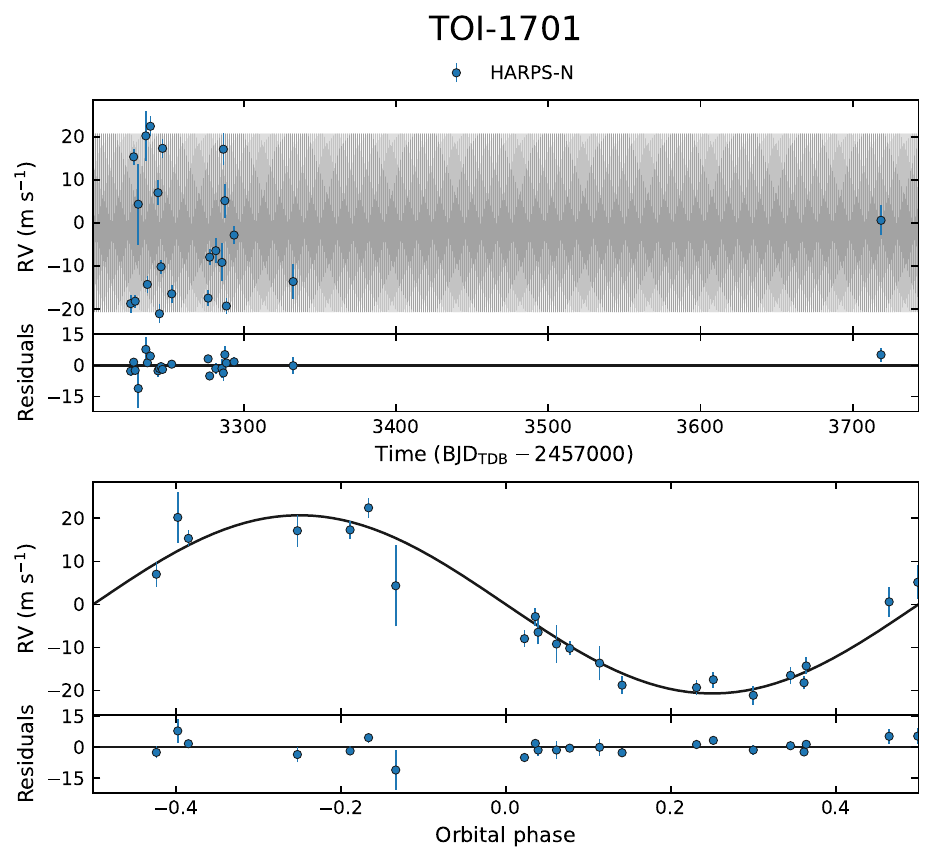}
\caption{RV time series and phase-folded RVs for TOI-1264~A (top), TOI-1491~A (middle), and TOI-1701~A (bottom), each with our orbit model overlaid in black.}
\label{fig:rv}
\end{figure}

\subsection{Radial Velocities}
\label{rvs}

Machine-readable tables with RV values are included in the Appendix.

\subsubsection{TNG/HARPS-N}
\label{harpsn}

We observed our targets with the HARPS-N spectrograph on the Telescopio Nazionale Galileo (TNG) at Roque de los Muchachos Observatory on La Palma in the Canary Islands, Spain. HARPS-N is a fiber-fed (1.0$\arcsec$ aperture), stabilized spectrograph spanning 383 to 693 nm and a resolution of R$\sim$115,000 \citep{Cosentino2012}. All spectra were reduced in the standard HARPS-N pipeline \citep{Dumusque2021} and the radial velocity (RV) is included as one of the data products. For all stars, we rule out double-lined spectroscopic binaries by investigating the cross-correlation function (CCF) of the spectrum with a binary mask. The full timeseries of each system can be seen in Figure \ref{fig:rv}. 

For TOI-1264~A, we obtained 5 spectra over an 83-day span from Nov 2024 to Jan 2025. The RVs were computed using the G2 mask. The median RV uncertainty is 2.80 \ms. For TOI-1491~A, we obtained 6 spectra in a 30 day span within October 2024. The RVs were computed using the G2 mask. The median RV uncertainty is 3.26 \ms. For TOI-1701~A, we obtained 22 spectra between 2023-10-08 and 2025-02-11, a span of 492 days. The RVs were computed using the K2 mask. The median RV uncertainty is 2.15 \ms. 

\subsubsection{WIYN/NEID}
\label{neid}

TOI-1264~A and TOI-1491~A were additionally observed with the NEID spectrograph on the WIYN telescope at Kitt Peak National Observatory in Arizona. The instrument is thermally and mechanically stable, as well as fiber fed (0.9$\arcsec$ aperture), and its bandpass runs from 380 to 930~nm and has a resolution of R$\sim$110k \citep{Halverson2016, Schwab2016, Robertson2019}. Within the NEID queue, we obtained 7 observations for TOI-1264~A within a 389 day span and the median RV uncertainty of these RVs is 4.0 \ms. We obtained 10 observations for TOI-1491~A within a 36 day span centered on Oct 2025 and the median RV uncertainty of these RVs is 3.0 \ms. The RVs come from the standard NEID reduction pipeline.

\subsubsection{Keck/HIRES}
\label{hires}

TOI-1264~A was also observed 4 times (one template) with the HIRES spectrograph on the Keck I telescope at Keck Observatory on Maunakea in Hawaii. The B3 decker (0.574$\arcsec$ width) was used to obtain the template spectrum and the RV spectra were taken using the C2 decker (0.861$\arcsec$ width). The median RV uncertainty is 0.80 \ms. The RVs were computed using the procedure from the California Planet Search \citep{Howard2010} by observing the star with a warm iodine cell in the light path in order to calibrate the wavelength solution \citep{Valenti1995, Butler1996}. These observations span a baseline of nearly 6 years, providing a limit on any long-term RV trends that might arise from additional outer planets. We do not detect any significant trend, see \S\ref{Planet} below. 

\subsection{Imaging}
\label{imaging}

\begin{figure}[t!]
\centering
\includegraphics[width=\columnwidth]{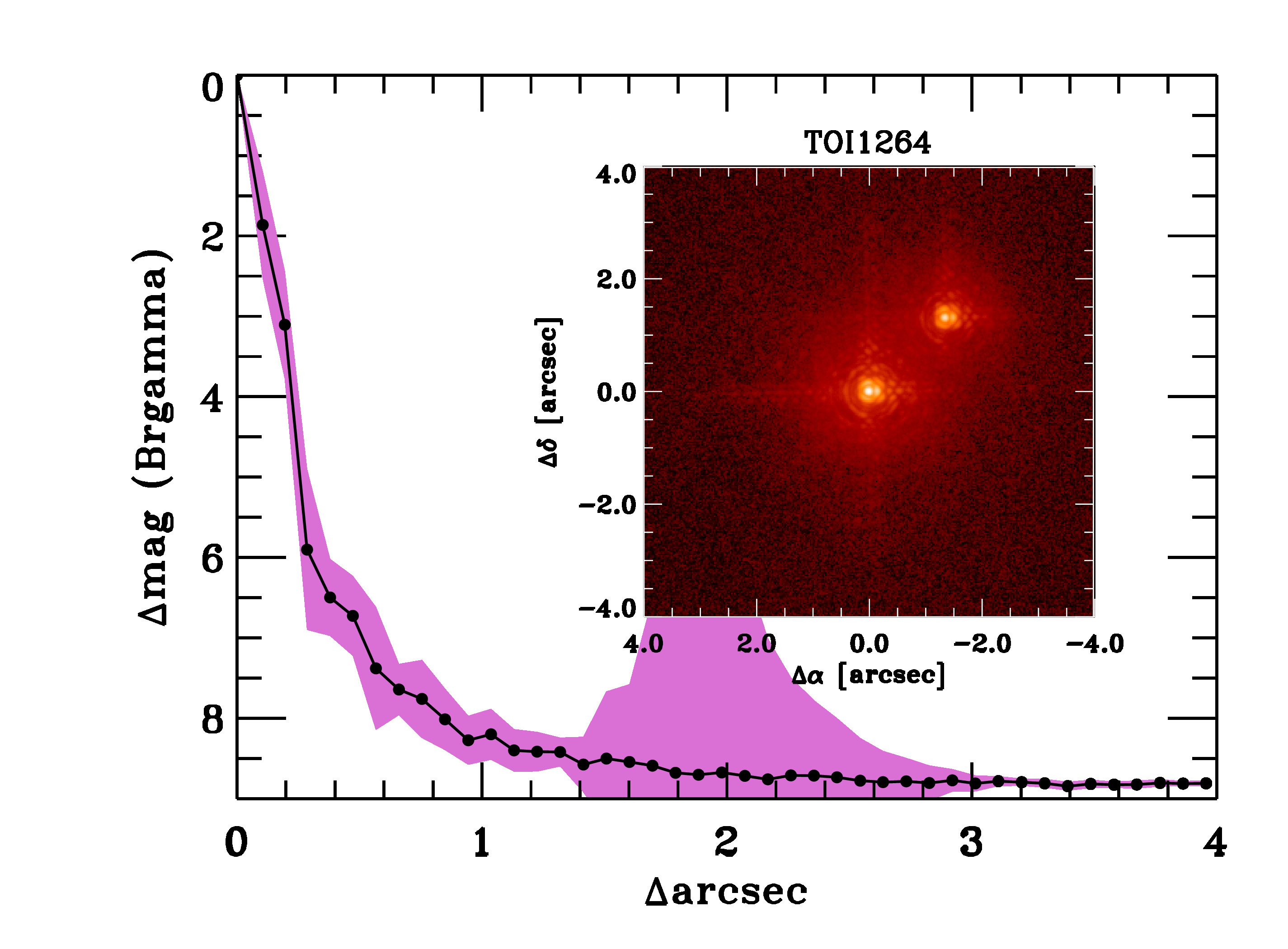}\\[0.5em]
\includegraphics[width=\columnwidth]{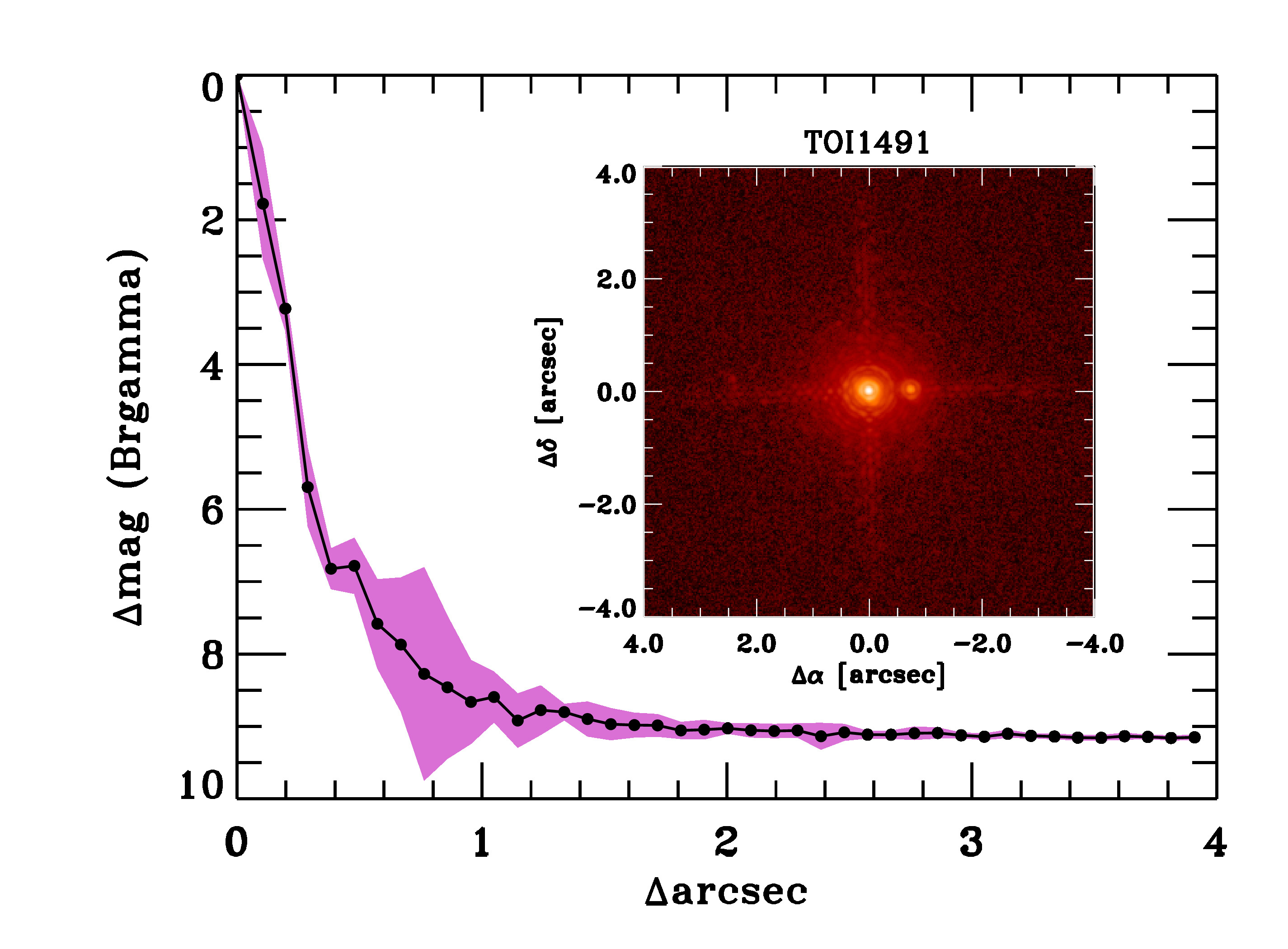}\\[0.5em]
\includegraphics[width=\columnwidth]{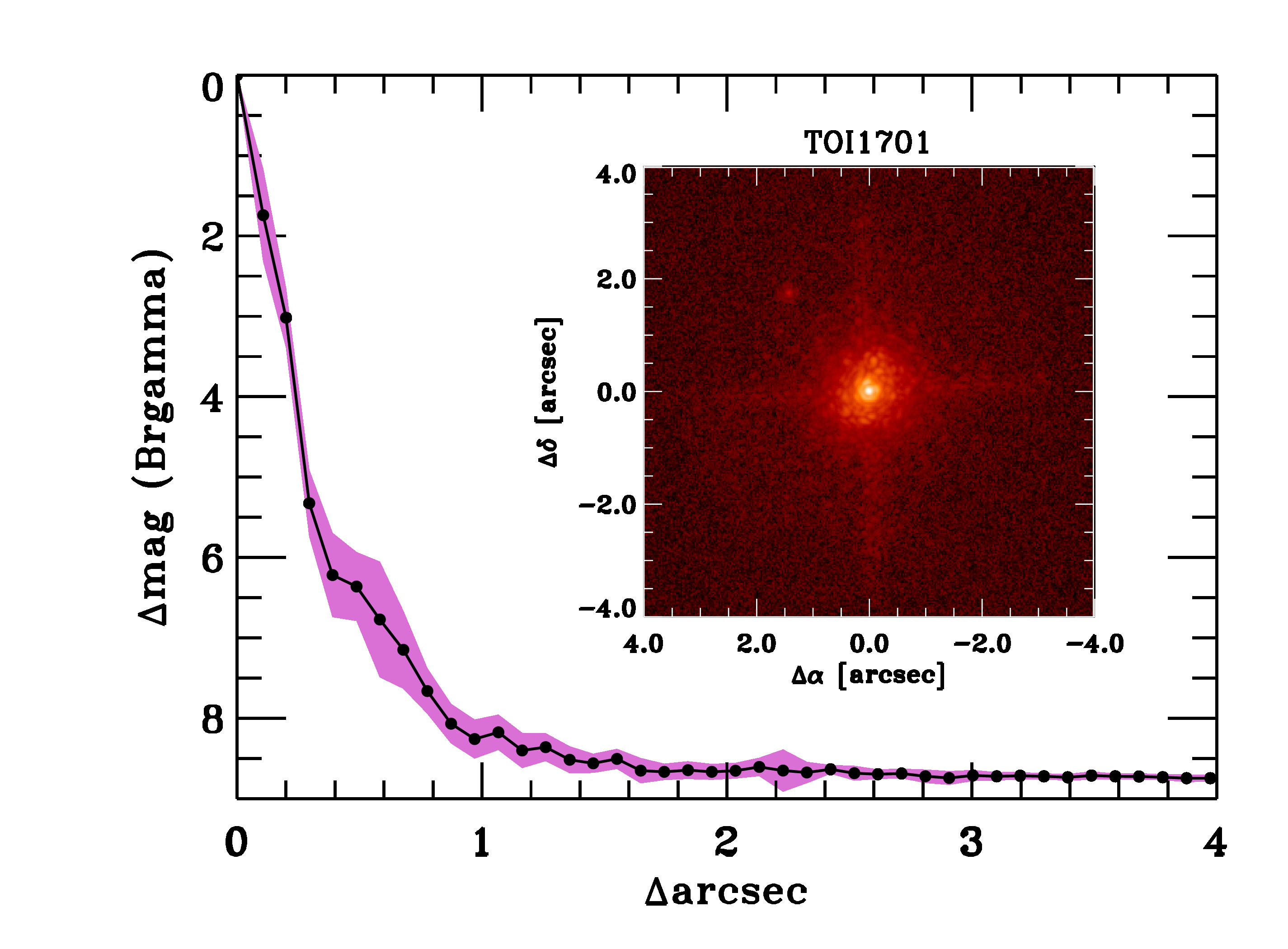}
\caption{High-contrast imaging of our targets from Palomar/PHARO in the Br$\gamma$ bandpass for the TOI-1264, TOI-1491, and TOI-1701 systems (top to bottom). Each image shows the companion stars. Additional images of all three stars from other facilities can be seen in the Appendix's Figure \ref{imagegrid}.}
\label{high_contrast}
\end{figure}

We observed these targets to produce high contrast images in an effort to discern possible binaries or background stars. This imaging is vital towards validating the planets as transiting the expected host, rather than a neighboring star, as well as quantifying any contaminating light from other stars that would cause an under-estimation of the planet radius. Our three targets were observed by many different facilities, see Figure \ref{high_contrast}. 

TOI-1264~B was resolved by \textit{Gaia} \citep{Gaia2016} and is known to be a bound binary \citep{elbadry2021}. We sought to test whether the companions to TOI-1491~A and TOI-1701~A are comoving. Using all available images described in this section for each star where the companion was in the FOV, we compared the angular separation of the centroids across epochs, finding both are consistent with each other and providing evidence for co-moving nature. TOI-1491~A's companion separation is consistent over a $\sim$4 year baseline, see \S\ref{sai} below, over which the proper motion of the primary would have changed the separation by an expected $\sim$0.17\arcsec using the proper motion of TOI-1491 and assuming a stationary background star. However, observations of the TOI-1701 system spans only $\sim$1 year which is not long enough for a difference in separation from the primary's motion to conclusively determine co-moving status. 

\subsubsection{Palomar/PHARO}
\label{palomar}

As part of our standard process for validating transiting exoplanets to assess the possible contamination of bound or unbound companions on the derived planetary radii \citep{Ciardi2015}, we observed the TOI-1264, TOI-1491, and TOI-1701 systems with high-resolution near-infrared adaptive optics (AO) imaging at Palomar Observatory with PHARO \citep{Hayward2001} behind the natural guide star AO system P3K \citep{Dekany2013}.

Observations were taken (TOI-1264: UT 2022 May 21; TOI-1491: UT 2020 January 08; TOI-1701: UT 2022 March 19) in a 3-point dither pattern with steps of 5\arcsec\, in the narrow-band $Br_{\gamma}$ $(\lambda_o = 2.1686; \Delta\lambda = 0.0326~\mu$m) and $H_{cont}$ $(\lambda_o = 1.5804; \Delta\lambda = 0.0232~\mu$m).  Each dither position was observed three times, offset in position from each other by 0.5\arcsec\, for a total of 9 frames. PHARO has a pixel scale of $0.025\arcsec\,$ per pixel for a total FOV of $\sim25\arcsec$.

The science frames were flat-fielded and sky-subtracted.  The sky frames were generated from the median of the 9 dithered science frames; each science image was then sky-subtracted and flat-fielded.  The reduced science frames were combined into a single image using a intra-pixel interpolation scheme that conserves flux, shifts the individual dithered frames by the appropriate fractional pixels, and median-coadds the frames.  The final resolution of the combined dithers was determined from the full-width at half maximum of the point spread function; 0.09\arcsec\, at 2\micron\ and 0.08\arcsec\, at 1.5\micron.

The sensitivities of the final combined AO image were determined by injecting simulated sources azimuthally around the primary target every $20^\circ$ at separations of integer multiples of the central source's full width at half max (FWHM) \citep{Furlan2017}. The brightness of each injected source was scaled until standard aperture photometry detected it with $5\sigma$ significance. The resulting brightness of the injected sources relative to the primary star set the contrast limits at that injection location. The final $5\sigma$ limit at each separation was determined from the average of all of the determined limits at that separation and the uncertainty on the limit was set by the rms dispersion of the azimuthal slices at a given radial distance.

For all three systems, we used the available imaging to estimate the secondary companion's stellar type. The Palomar/PHARO instrument proved best suited for this as it contains both a wide enough FOV to capture all three companions and there are images in two filters, H-cont and Br$\gamma$  which most closely match the H and Ks bands. For each star, we measured fluxes in both filters through aperture photometry out to 1.5 times the FWHM and computed their flux ratios which were used to compute delta magnitudes, assuming that the catalog-reported magnitudes are the combined light of both stars. We then compute the H-cont-Br$\gamma$ colors, as well as the Ks absolute magnitude, which we use to find the best matching stellar type via the $\chi^2$ minimum with the values in the table of stellar colors in \citet{MamajekPecaut}. 

For TOI-1264~A, we measure H-cont-Br$\gamma$ color to be 0.125 $\pm$ 0.046, its $M_{Ks}$ = 3.73 $\pm$ 0.03. This best corresponds to a G9V (5380 K) dwarf, which is one spectral subtype hotter than we report in our stellar characterization, see \S\ref{Stellar}. For TOI-1264~B, we measure an H-Ks color of 0.218 $\pm$ 0.054,  $M_{Ks}$ = 4.67 $\pm$ 0.03, which best corresponds to a K7 dwarf (4100 K). 

For TOI-1491~A, we measure H-cont-Br$\gamma$ color to be 0.123 $\pm$ 0.028, its $M_{Ks}$ = 2.85 $\pm$ 0.02. This best corresponds to a F9V (6050 K) dwarf, which is three spectral subtypes hotter than we report in our stellar characterization. For TOI-1491~B, we measure an H-Ks color of 0.297 $\pm$ 0.049, $M_{Ks}$ = 6.13 $\pm$ 0.04, which best corresponds to a M2.5 dwarf (3470 K).

For TOI-1701~A, we measure H-cont-Br$\gamma$ color to be 0.222 $\pm$ 0.036, its $M_{Ks}$ = 3.98 $\pm$ 0.02. This best corresponds to a K3 (4830 K) dwarf, which matches the type we report in our stellar characterization. For TOI-1701~B, we measure an H-Ks color of 0.375 $\pm$ 0.056, $M_{Ks}$ = 10.67 $\pm$ 0.04, which best corresponds to a M9.5 dwarf (2350 K).

\subsubsection{Gemini/'Alopeke}
\label{gemini}

The TOI-1491 and TOI-1701 systems were observed on UT 2020 December 3 and UT 2021 February 9, respectively, with the 'Alopeke speckle instrument on the 8.1 m Gemini North telescope on Mauna Kea, Hawaii \citep{Scott2021}. The targets were observed simultaneously in two narrow-band filters, centered at 562 and 832 nm. A certain number of sets of 1000 x 0.06 s exposures were obtained and reduced using the standard reduction pipeline (see \citet{Howell2011}); for TOI-1491, it was four sets, while for TOI-1701, it was ten sets. The output data products include reconstructed images and 5$\sigma$ contrast curves to provide limits on companion detections. 

For the TOI-1491 system, we detect one companion at a separation of 0.75\arcsec\, and position angle 270 degrees in the 832 nm data; its $\Delta\mathrm{mag}$ value with respect to the primary is 4.5 mag. No other companions with differential magnitudes between ~4.5 and ~8 mag between 0.1\arcsec\, and 1.2\arcsec\, are detected, and we can exclude brighter companions down to the diffraction limit of the telescope (20 mas). 

Due to the small FOV, we do not detect any companions around TOI-1701~A; at 832 nm, we can exclude companions fainter by ~5.4 to 6.0 mag compared to the primary between 0.1\arcsec\, and 1.2\arcsec\, and brighter ones within 0.1\arcsec.

\begin{table*}
\centering
\caption{Stellar parameters.}
\label{tab:stellar}
\begin{tabular}{lcccl}
\hline\hline
Parameter & TOI-1264 A & TOI-1491 A & TOI-1701 A & Source \\
\hline
\multicolumn{5}{c}{\textit{Identifiers}} \\
TIC & 416195870 & 53875855 & 274215536 & \citet{Stassun2019} \\
Gaia DR3 & 2142949231985222784 & 362760466898749696 & 958011112711303552 & \citet{GaiaDR3} \\
2MASS & J19085805+5720392 & J00583665+3408538 & J06393555+4207536 & \citet{Skrutskie2006} \\
\multicolumn{5}{c}{\textit{Astrometry}} \\
$\alpha_{\rm J2000}$ & 19:08:58.079 & 00:58:36.662 & 06:39:35.555 & \citet{GaiaDR3} \\
$\delta_{\rm J2000}$ & +57:20:39.06 & +34:08:53.73 & +42:07:53.65 & \citet{GaiaDR3} \\
$\mu_{\alpha}\cos\delta$ (mas\,yr$^{-1}$) & $12.209 \pm 0.015$ & $36.534 \pm 0.019$ & $7.725 \pm 0.017$ & \citet{GaiaDR3} \\
$\mu_{\delta}$ (mas\,yr$^{-1}$) & $-13.351 \pm 0.015$ & $-50.154 \pm 0.014$ & $-53.378 \pm 0.014$ & \citet{GaiaDR3} \\
$\varpi$ (mas) & $7.025 \pm 0.011$ & $4.802 \pm 0.021$ & $8.075 \pm 0.016$ & \citet{GaiaDR3} \\
Distance (pc) & $142.35 \pm 0.23$ & $208.23 \pm 0.94$ & $123.83 \pm 0.25$ & This Work$^{(1)}$ \\
$\gamma_{\rm RV}$ (km\,s$^{-1}$) & $-31.01 \pm 0.37$ & $-20.01 \pm 0.45$ & $36.68 \pm 0.36$ & \citet{GaiaDR2} \\
\multicolumn{5}{c}{\textit{Photometry (combined system)}} \\
$B_{\rm T}$ & - & $11.951 \pm 0.096$ & - & \citet{Hog2000} \\
$V_{\rm T}$ & - & $11.027 \pm 0.066$ & - & \citet{Hog2000} \\
$B$     & $12.299 \pm 0.01$ & - & $12.843\pm0.022$ & \citet{Henden2016} \\ 
$V$     & $11.241 \pm 0.04$ & $10.997\pm 0.064$ & $11.852\pm 0.045$ & \citet{Henden2016} \\ 
$g'$     & - & - & $12.364\pm0.036$ & \citet{Henden2016} \\
$r'$     & - & $10.819\pm0.052$ & $11.454\pm0.071$ &  \citet{Henden2016} \\
$i'$     & - & $10.636\pm0.050$ & $11.171\pm0.068$ & \citet{Henden2016} \\
$G$ & $11.201 \pm 0.003$ & $10.852 \pm 0.003$ & $11.547 \pm 0.003$ & \citet{GaiaDR3}$^{(2)}$ \\
$J$ & $9.935 \pm 0.030$\,$^{(3)}$ & $9.743 \pm 0.022$ & $10.057 \pm 0.023$ & \citet{Skrutskie2006} \\
$H$ & $9.612 \pm 0.037$\,$^{(3)}$ & $9.484 \pm 0.022$ & $9.659 \pm 0.031$ & \citet{Skrutskie2006} \\
$K_s$ & $9.476 \pm 0.025$\,$^{(3)}$ & $9.354 \pm 0.017$ & $9.437 \pm 0.019$ & \citet{Skrutskie2006} \\
$W1$ & - & $9.355 \pm 0.022$ & $9.422 \pm 0.022$ & \citet{Cutri2013} \\
$W2$ & - & $9.385 \pm 0.020$ & $9.502 \pm 0.021$ & \citet{Cutri2013} \\
$W3$ & - & $9.323 \pm 0.029$ & $9.392 \pm 0.040$ & \citet{Cutri2013} \\
$A_{\rm V}$ & $<0.14$ & $<0.12$ & $<0.22$ & This Work$^{(1)}$ \\
\multicolumn{5}{c}{\textit{Stellar Parameters}} \\
Spectral Type & K0V & G2V & K3V & \citet{MamajekPecaut} \\
$T_{\rm eff}$ (K) & $5240 \pm 78$ & $5800 \pm 105$ & $4849 \pm 89$ & This Work$^{(4)}$ \\
$[{\rm Fe/H}]$ (dex) & $0.34 \pm 0.07$ & $0.15 \pm 0.09$ & $0.26 \pm 0.10$ & This Work$^{(4)}$ \\
$\log g$ (cgs) & $4.500^{+0.037}_{-0.041}$ & $4.267 \pm 0.044$ & $4.554 \pm 0.028$ & This Work$^{(1)}$ \\
$v_{\rm mic}$ (km\,s$^{-1}$) & $0.87 \pm 0.12$ & $0.98 \pm 0.05$ & $0.70 \pm 0.20$ & This Work$^{(4)}$ \\
$v_{\rm mac}$ (km\,s$^{-1}$) & $3.27 \pm 0.22$ & $3.78 \pm 0.19$ & $2.06 \pm 0.25$ & This Work$^{(5)}$ \\
$v\sin i$ (km\,s$^{-1}$) & $<1.01$ & $<1.46$ & $1.76 \pm 0.33$ &  This Work$^{(6)}$\\
$R_\star$ ($R_\odot$) & $0.900 \pm 0.038$ & $1.262^{+0.044}_{-0.041}$ & $0.801^{+0.024}_{-0.023}$ & This Work$^{(1)}$ \\
$M_\star$ ($M_\odot$) & $0.931^{+0.049}_{-0.044}$ & $1.076^{+0.076}_{-0.074}$ & $0.838^{+0.037}_{-0.035}$ & This Work$^{(1)}$ \\
$L_\star$ ($L_\odot$) & $0.553^{+0.055}_{-0.052}$ & $1.630^{+0.095}_{-0.090}$ & $0.322^{+0.022}_{-0.019}$ & This Work$^{(1)}$ \\
$\rho_\star$ (g\,cm$^{-3}$) & $1.81 \pm 0.23$ & $0.754^{+0.100}_{-0.090}$ & $2.300^{+0.210}_{-0.200}$ & This Work$^{(1)}$ \\
Age (Gyr) & $5.9^{+4.8}_{-4.0}$ & $6.6^{+3.3}_{-2.7}$ & $6.8 \pm 4.7$ & This Work$^{(1)}$\\
\hline
\end{tabular}
\tablecomments{%
(1) From the {\tt EXOFASTv2} modeling.
(2) Not used in the SED fitting for its wide bandpass, as recommended by \citet{Eastman2019}.
(3) Corrected for the contamination from the stellar companion (see Sect.~\ref{palomar}).
(4) From the HARPS-N spectral analysis.
(5) Estimated from \citet{Lubin2026}.
(6) Following methods in Lubin et al. (in prep). Upper limits are quoted at $2\sigma$.
}

\end{table*}

\begin{table}
\centering
\caption{Companion Stellar Parameters.}
\label{tab:stellarcompanions}
\scriptsize
\setlength{\tabcolsep}{2.5pt}
\begin{tabular}{@{}lccc@{}}
\hline\hline
Parameter & TOI-1264 B & TOI-1491 B & TOI-1701 B \\
\hline
$G$ & $13.070 \pm 0.001^{(1)}$ & -- & -- \\
$J$ & $11.232 \pm 0.030$ & -- & -- \\
$H$ & $10.645 \pm 0.037$ & $12.987 \pm 0.036$ & $16.507 \pm 0.043$ \\
$K_s$ & $10.427 \pm 0.025$ & $12.691 \pm 0.033$ & $16.131 \pm 0.035$ \\
Sep.\ (\arcsec) & $1.88 \pm 0.02$ & $0.74 \pm 0.01$ & $2.25 \pm 0.02$ \\
Sep.\ (AU) & $266.8 \pm 3.0$ & $152.5 \pm 2.1$ & $278.3 \pm 3.3$ \\
$H-K_s$ & $0.218 \pm 0.054$ & $0.297 \pm 0.049$ & $0.375 \pm 0.056$ \\
$M_{K_s}$ & $4.67 \pm 0.03$ & $6.13 \pm 0.04$ & $10.76 \pm 0.04$ \\
SpT$^{(2)}$ & K2V & M2.5V & M9.5V \\
$T_{\rm eff}$ (K) & $4170 \pm 150$ & - & - \\
$[{\rm Fe/H}]$ (dex) & $0.34 \pm 0.07$ & - & - \\
$\log g$ (cgs) & $4.641^{+0.037}_{-0.032}$ & - & - \\
$R_\star$ ($R_\odot$) & $0.659^{++0.029}_{-0.033} $ & - & - \\
$M_\star$ ($M_\odot$) & $0.691^{+0.035}_{-0.040}$ & - & - \\
$L_\star$ ($L_\odot$) & $0.119^{+0.018}_{-0.020}$ & - & -  \\
$\rho_\star$ (g\,cm$^{-3}$) & $3.41^{++0.48}_{-0.36}$ & - & - \\
Age (Gyr) & $6.6^{+4.9}_{-4.6}$ & - & - \\
\hline
\end{tabular}

\vspace{0.3em}
\begin{minipage}{\columnwidth}
\footnotesize
(1) \citet{GaiaDR3}\\
(2) \citet{MamajekPecaut} using H-Ks and $M_{Ks}$\\
All other values from This Work.
\end{minipage}
\end{table}

\subsubsection{WIYN/NESSI}
\label{wiyn}

On the night of UT 2019 November 16, the TOI-1264 system was observed with the NESSI speckle imager \citep{Scott2019}, mounted on the 3.5 m WIYN telescope at Kitt Peak. NESSI simultaneously acquires data in two bands centered at 562 nm and 832 nm using high speed electron-multiplying CCDs (EMCCDs). We collected and reduced the data following the procedures described in \citet{Howell2011}. The resulting reconstructed image achieved a contrast of $\Delta\mathrm{mag} \sim 4.9$ at a separation of 1\arcsec\, in the 832\ nm band. The companion is detected at a separation of $1.903\arcsec$ with $\Delta\mathrm{mag} = 2.65$ at 562 nm, and at $1.896\arcsec$ with $\Delta\mathrm{mag} = 1.82$ at 832 nm.

NESSI was also used to observe the TOI-1701 system on the night of UT 2021 April 1 using the same pair of filters. No companions were found within $1.2\arcsec$ of TOI-1701. Contrast limits at a separation of 1\arcsec\, were $\sim 4.8$ at 562~nm and $\sim 5$ at 832~nm. The companion imaged from other facilities at $\sim$2.25\arcsec\, is outside the NESSI FOV. 

\subsubsection{Lick/SHARCS}
\label{lick}

We observed the TOI-1264 system on UT 2019 November 12 and TOI-1701 on UT 2019 November 30 using the ShARCS camera on the Shane 3 m telescope at Lick Observatory \citep{2012SPIE.8447E..3GK, 2014SPIE.9148E..05G, 2014SPIE.9148E..3AM}. Observations were taken with the Shane adaptive optics system in natural guide star mode in order to search for nearby, unresolved stellar companions. We collected a single sequence of observations using a $Ks$ filter ($\lambda_0 = 2.150$ $\mu$m, $\Delta \lambda = 0.320$ $\mu$m). For TOI-1264, we additionally acquired a sequence of observations using a $J$ filter ($\lambda_0 = 1.238$ $\mu$m, $\Delta \lambda = 0.271$ $\mu$m). We reduced the data using the publicly available \texttt{SImMER} pipeline \citep{2020AJ....160..287S, 2022PASP..134l4501S}.\footnote{https://github.com/arjunsavel/SImMER} Our observations of the TOI-1264 system identified a stellar companion with a separation of $\sim2\arcsec$ from the primary that is $\sim$0.89 magnitudes fainter than the primary in $Ks$ and $\sim$1.25 magnitudes fainter in $J$. We failed to identify any companions in our observations of the TOI-1701 system; the companion reported by other observations is below our detection threshold ($\Delta_{Ks} \sim 6$ at 2\arcsec). More information about these observations can be found in Dressing et al. (submitted).

\subsubsection{SAI}
\label{sai}

The TOI-1491 system was observed on UT 2020 December 2, UT 2021 July 20, and UT 2024 August 28 with the speckle polarimeter on the 2.5 m telescope at the Caucasian Observatory of Sternberg Astronomical Institute (SAI) of Lomonosov Moscow State University. For the first two epochs electron multiplying CCD Andor iXon 897 was used as a detector, the last epoch was obtained with the upgraded version of the instrument, equipped with a CMOS Hamamatsu ORCA-quest \citep{Strakhov2023}. The atmospheric dispersion compensator was active, which allowed using the $I_\mathrm{c}$ band. The angular resolution was 0.083\arcsec. In all epochs a stellar companion was detected. The separation and PA were $(0.7516\pm0.0081, 270.16\pm0.20)$, $(0.7568\pm0.0078, -90.44\pm0.11)$, $(0.7481\pm0.0028, 269.76\pm0.21)$ for the three epochs, respectively. The change in the companion's position with respect to primary over the considered period of time was insignificant. The flux ratio of the secondary companion was quite stable among epochs: $0.0128\pm0.0009$, $0.0117\pm0.0004$, $0.0114\pm0.0008$.

The TOI-1701 system was observed on UT 2020 October 22 with the EMCCD-based version of speckle polarimeter. No stellar companions were detected. The detection limits at distances $0.25$ and $1.0\arcsec$ from the star are $\Delta\mathrm{mag}$ of 4.2 and $5.7$, respectively. The companion revealed by PHARO with $\Delta\mathrm{mag}=6.6$ at $2.2~\mu m$ could not be detected by the speckle polarimeter due to high contrast.

\section{Characterization}
\label{Characterization}

\begin{table*}
\centering
\caption{Joint TESS + RV \texttt{allesfitter} results. Values are posterior medians with 68\% credible intervals.}
\label{tab:planet}
\begin{tabular}{lccc}
\hline\hline
Parameter & TOI-1264\,b & TOI-1491\,b & TOI-1701\,b \\
\hline
\multicolumn{4}{c}{\textit{Modeled parameters}} \\
\hline
Orbital period, $P$ (days) & $2.74416685^{+0.00000019}_{-0.00000013}$ & $4.4902632 \pm 0.0000032$ & $1.33416837^{+0.00000054}_{-0.00000056}$ \\
Transit midpoint, $T_0$ (BJD$_\mathrm{TDB}$) & $2459672.517607 \pm 0.000052$ & $2460232.99457 \pm 0.00024$ & $2460126.84238 \pm 0.00026$ \\
Total transit duration, $T_{14}$ (hours) & $1.6545^{+0.0071}_{-0.0068}$ & $3.192^{+0.020}_{-0.018}$ & $1.416 \pm 0.020$ \\
Host density from transit, $\rho_\star$ (g\,cm$^{-3}$) & $1.798^{+0.073}_{-0.070}$ & $0.895^{+0.084}_{-0.082}$ & $1.31^{+0.17}_{-0.15}$ \\
TESS jitter, $\sigma_\mathrm{TESS}$ (ppt) & $1.5432^{+0.0038}_{-0.0039}$ & $1.211 \pm 0.017$ & $1.702 \pm 0.013$ \\
Transit depth, $\delta$ (ppt) & $5.095 \pm 0.021$ & $2.573^{+0.051}_{-0.045}$ & $2.513^{+0.045}_{-0.046}$ \\
Radius ratio, $R_p/R_\star$ & $0.07189^{+0.00036}_{-0.00032}$ & $0.04723^{+0.00055}_{-0.00053}$ & $0.0545^{+0.0011}_{-0.0010}$ \\
Inclination, $i$ (deg) & $84.81 \pm 0.12$ & $87.01 \pm 0.37$ & $80.68^{+0.58}_{-0.62}$ \\
Impact parameter, $b$ & $0.8098^{+0.0074}_{-0.0077}$ & $0.513^{+0.045}_{-0.050}$ & $0.806 \pm 0.019$ \\
Eccentricity, $e$ & 0 (fixed) & 0 (fixed) & 0 (fixed) \\
RV semi-amplitude, $K$ (m\,s$^{-1}$) & $24.5^{+2.8}_{-3.2}$ & $8.2 \pm 1.2$ & $20.82^{+0.74}_{-0.72}$ \\
\hline
\multicolumn{4}{c}{\textit{Derived parameters}} \\
\hline
Planet radius, $R_p$ ($R_\oplus$) & $7.06 \pm 0.30$ & $6.51 \pm 0.23$ & $4.76 \pm 0.17$ \\
Planet mass, $M_p$ ($M_\oplus$) & $51.2^{+7.1}_{-7.2}$ & $20.8^{+3.7}_{-3.5}$ & $39.0^{+3.1}_{-2.9}$ \\
Planet density, $\rho_p$ (g\,cm$^{-3}$) & $0.80^{+0.19}_{-0.16}$ & $0.415^{+0.099}_{-0.083}$ & $1.98^{+0.29}_{-0.25}$ \\
Semi-major axis, $a$ (AU) & $0.0374^{+0.0017}_{-0.0016}$ & $0.0578 \pm 0.0027$ & $0.01854^{+0.00095}_{-0.00092}$ \\
Scaled semi-major axis, $a/R_\star$ & $8.94 \pm 0.12$ & $9.84^{+0.30}_{-0.31}$ & $4.97 \pm 0.20$ \\
Equilibrium temperature, $T_\mathrm{eq}$ (K) & $1134 \pm 17$ & $1196^{+27}_{-25}$ & $1406^{+31}_{-30}$ \\
\hline
\end{tabular}
\end{table*}

\subsection{Stellar Modeling}
\label{Stellar}
Stellar atmospheric parameters were derived using PySME, the Python implementation of Spectroscopy Made Easy \citep{piskunov2017, jian2026}. We adopted MARCS plane-parallel model atmospheres \citep{gustafsson2008} alongside a custom-optimized line list originally retrieved from the VALD database \citep{vald}. Prior to the analysis, the continuum normalization of the spectra was performed using the neural network tool SUPPNet \citep{suppnet}. The parameters were constrained by simultaneously fitting Fe {\sc i}, Fe {\sc ii}, Ti {\sc i}, and Ti {\sc ii} lines, utilizing the Levenberg-Marquardt minimization algorithm native to PySME. Macroturbulence was fixed using the empirical calibration by \citet{Lubin2026}, while the projected rotational velocity ($v\sin i$) was left as a free parameter. 

\begin{figure}[h!]
\centering
\vspace{-0.25 cm}
\includegraphics[width=0.99\linewidth]{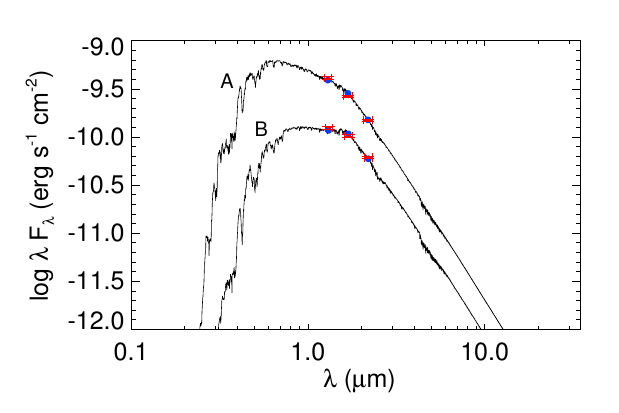}\\[0.4em]
\vspace{-0.25 cm}
\includegraphics[width=0.99\linewidth]{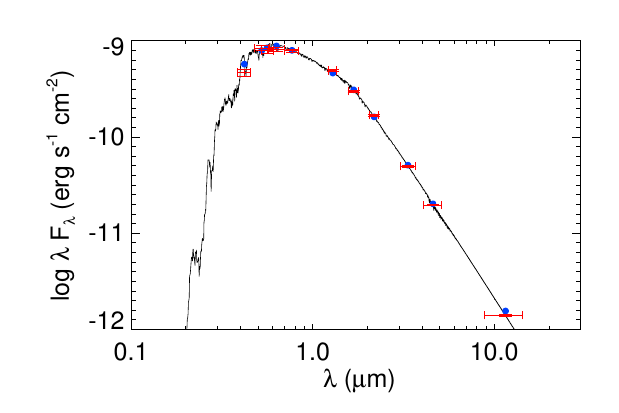}\\[0.4em]
\vspace{-0.25 cm}
\includegraphics[width=0.99\linewidth]{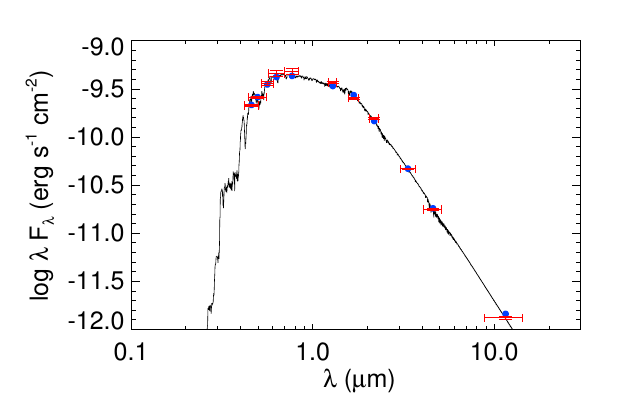}
\caption{Spectral energy distributions of the host stars TOI-1264~A/B (top), TOI-1491~A (middle), and TOI-1701~A (bottom). The broad band flux measurements from the used magnitudes (see Table~\ref{tab:stellar}) are shown in red, and the corresponding theoretical values with blue circles. The non-averaged best-fit model is displayed with a black solid line.} 
\label{fig:stellarSED}
\end{figure}

We determined the mass, radius, and age of each host star with {\tt EXOFASTv2} \citep{2017ascl.soft10003E, Eastman2019} by simultaneously modeling their spectral energy distribution (SED) and the MESA Isochrones and Stellar Tracks (MIST, \citealt{Paxton2015}) (see \citealt{Eastman2019} and \citealt{Naponiello2025a} for more details). To this end, we imposed Gaussian priors on the $T_{\rm eff}$ and [Fe/H] from our spectral analysis, as well as on the Gaia DR3 parallaxes. In Table~\ref{tab:stellar}, for each star we list both the magnitudes\footnote{We discarded magnitudes with uncertainties greater than 0.1 for their poor precision and/or accuracy.} used to sample the SED and the stellar parameters, along with their 1$\sigma$ uncertainties. For TOI-1264~A, more specifically, we found that its magnitudes are significantly contaminated by the bound stellar companion TOI-1264~B at a distance of $\sim 2\arcsec$, and decided to use the 2MASS $J$, $H$, and $K_s$ magnitudes only. Indeed, for these magnitudes we were able to estimate the mutual TOI-1264\,A and B contamination from the ShARCS and PHARO high-resolution images (see Sect.~\ref{palomar}). We also performed a stellar modeling of the TOI-1264~B with the same {\tt EXOFASTv2} code, using the corrected 2MASS $J$, $H$, and $K_s$ magnitudes, and adopting Gaussian priors on its Gaia DR3 parallax and metallicity (assumed to be the same as TOI-1264~A), while its $T_{\rm eff}$ is in principle unknown. We note that while \citet{elbadry2021} finds the two stars to be bound, the Gaia DR3 parallax for the B component is inconsistent from the A component's parallax at 2.7$\sigma$. Additionally, while the proper motions in RA are consistent at 1.3$\sigma$, the proper motions in declination are not consistent to 22$\sigma$ sigma. Given the B component's high RUWE (2.508), this is likely due to an underestimation of uncertainties, as the B component could itself be a binary. The best-fit models of the TOI-1264~A/B, 1491~A, and 1701~A SEDs is shown in Fig.~\ref{fig:stellarSED}, and the parameters of TOI-1264~B are given in Table~\ref{tab:stellarcompanions}

\subsection{Planet Modeling}
\label{Planet}

For each system, we first performed an initial investigation  using the RVs only with \texttt{radvel} \citep{radvel}. We set strict Gaussian priors on the period and transit midpoint as reported by ExoFOP. These models all showed signals consistent with the expected planets and each favored zero eccentricity and no long term trend in model comparison. We do not find evidence for additional planets in the systems. We used these models as preliminary insights into the systems.

We then jointly modeled photometry and RV data for these planetary systems using \texttt{allesfitter} \citep{allesfitter-paper, allesfitter-code}. For each system, we set up priors in a consistent manner. First, for each bandpass of each instrument in the photometry dataset, we applied $\mathcal{U}$(0,1) priors on the parameterized quadratic limb darkening coefficients, $q_1$ and $q_2$ from \citet{Kipping2013}. TOI-1491~A and TOI-1701~A both have TESS 30 minute cadence photometry alongside 2 minute cadence photometry. Because the transit durations are of order of $\sim$2 hours, ingress and egress are smeared by the 30-minute integrations and so we increase the subsampling to 10x for the 30 minute cadence data. To do this within \texttt{allesfitter} we treat this data as a separate ``instrument'', which we enforce to have the same limb darkening coefficients as the 2 minute cadence data. We applied an uninformative $\mathcal{U}$(-10,-4) prior on the logarithm of the jitter for each data set. Additionally, for each RV data set, we apply a $\mathcal{U}$(-12,-4) prior on the logarithm of the jitter and for TOI-1264~A and TOI-1491~A where we have RV data from multiple instruments, we apply a uniform prior on the offsets which covers $\pm$100 \ms\, from the mean value of the RVs for each instrument. 

For each planet, we apply uniform priors on both the period and midpoint time, spanning the $\pm3\sigma$ ranges reported by ExoFOP. We then place a prior on the ratio of the planet to stellar radius as uniform to sample planet radii between 3 \rearth\, and 10 \rearth. Then for each star, we place the same uniform priors on $(R_b + R_*)/a_b$ of $\mathcal{U}$(0.01, 0.05), on $\cos i$ of $\mathcal{U}$(0,1), and on RV semi-amplitude $K$ of $\mathcal{U}$(0, 0.1) in \kms. Additionally, we fix each planet's eccentricity and argument of periastron to zero. Lastly, we placed a Gaussian prior on each star's bulk density according to the value in Table \ref{tab:stellar}. All priors on planet and instrument parameters are described in the Appendix's Table \ref{tab:priors}.

For each model, we ran \texttt{allesfitter}'s \texttt{dynesty} nested sampler with 500 live points. We ran with \texttt{fast\_fit} so that only a third of the phase window around the transit is kept. The model was considered converged when the estimated evidence improvement $\Delta Z< 0.01$ which was achieved for all three systems. Notably, we find $>5\sigma$ masses for all three planets: $51.2^{+7.1}_{-7.2}$\,\mearth\, for TOI-1264~A~b, $20.8^{+3.7}_{-3.5}$\,\mearth\, for TOI-1491~A~b, and $39.0^{+3.1}_{-2.9}$\,\mearth\, for TOI-1701~A~b. With the modeled radii, we further derived densities for each planet: $0.80^{+0.19}_{-0.16}\,\mathrm{g\,cm^{-3}}$ for TOI-1264~A~b, $0.415^{+0.099}_{-0.083}\,\mathrm{g\,cm^{-3}}$ for TOI-1491~A~b, and $1.98^{+0.29}_{-0.25}\,\mathrm{g\,cm^{-3}}$ for TOI-1701~A~b. All posteriors from these models are listed in Tables \ref{tab:planet} and \ref{tab:ld_jitter}. Figure \ref{fig:rv} shows the RV models over the data for each system. 

For each system, we investigated the HARPS-N Bisector Span measurements as a proxy for stellar activity. We find modest correlations between the bisector spans and the corresponding RV values, with Pearson Correlation Coefficients of 0.44, -0.33, and 0.47 for TOI-1264~A, TOI-1491~A, and TOI-1701~A, respectively. However, only TOI-1701~A's correlation is statistically significant with a p-value of 0.03. That said, a periodogram of the bisector spans for TOI-1701~A show no significant power near the planet period.

\begin{figure}[t!]
\centering
\includegraphics[width=0.5\textwidth]{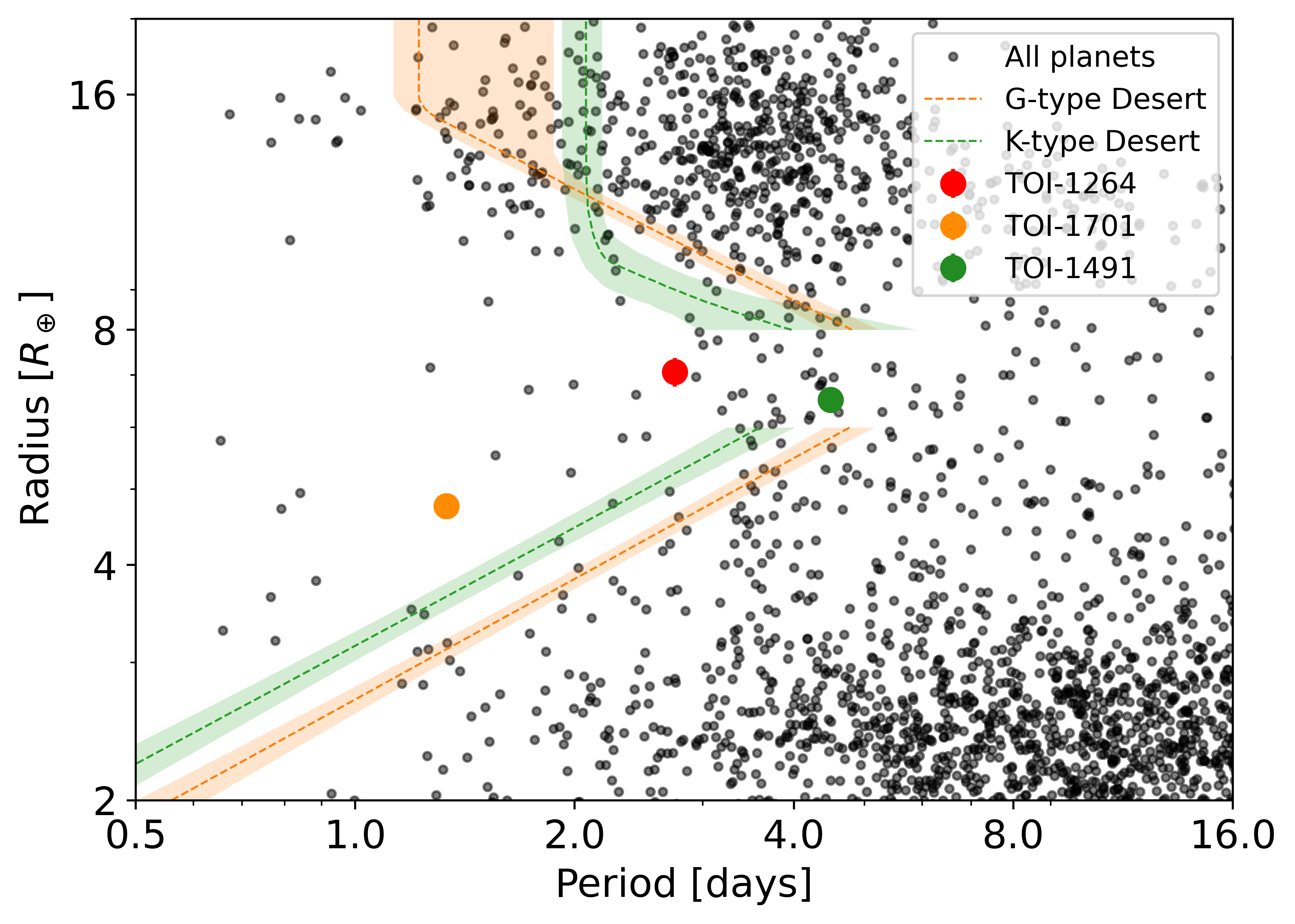}
\includegraphics[width=0.5\textwidth]{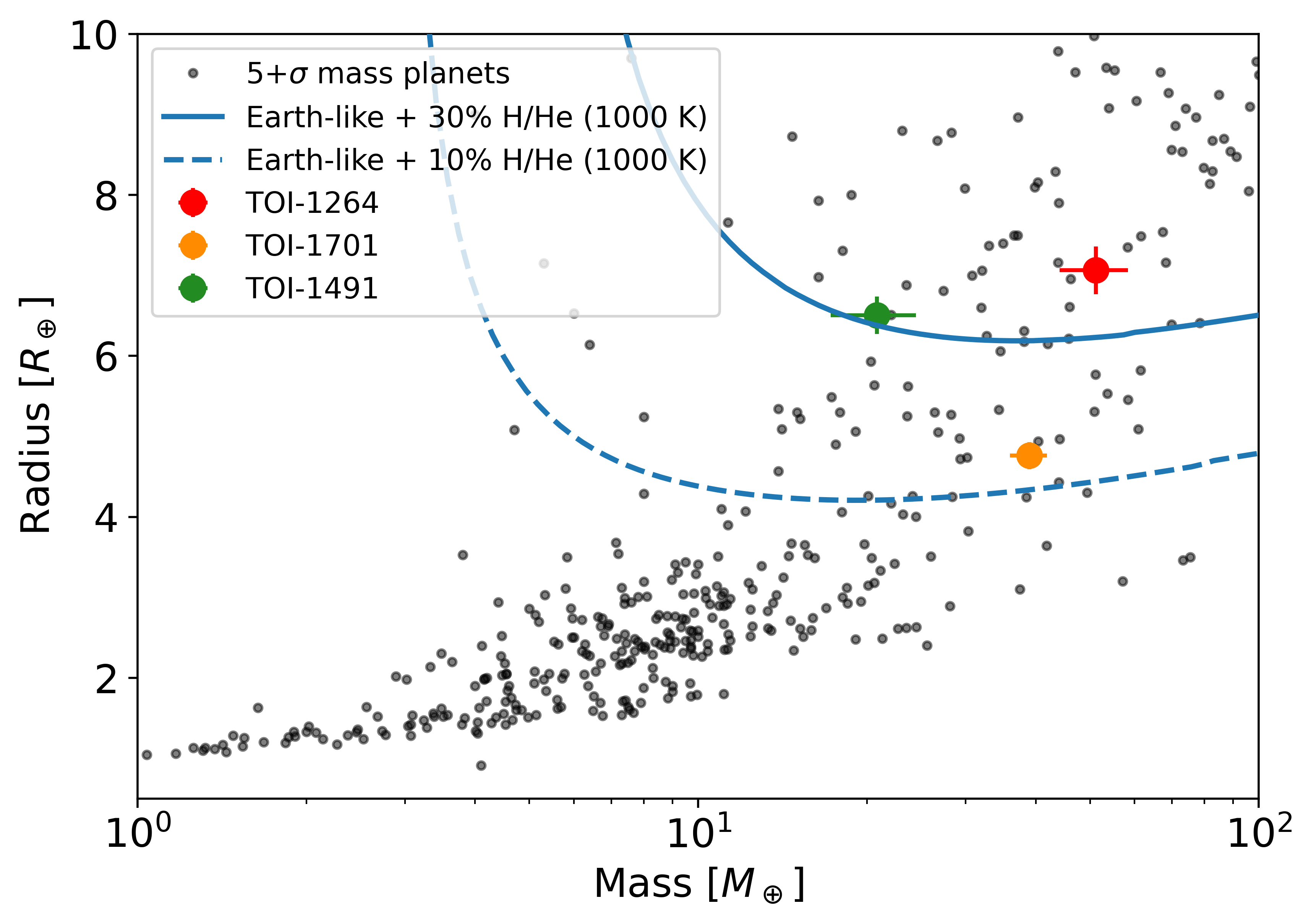}
\caption{\textbf{Top}: All three planets sit within the Neptune Desert, as defined by \citet{Cui2026}, whose model lines are shown. Black points are all transiting planets as sourced from the Exoplanet Archive, access date: 2026-10-28. \textbf{Bottom:} In the radius-mass plane, set against only planets with $>5\sigma$ masses, the three planets sit in an under populated space. Compositions lines from \citet{Skinner2026} are shown for planets at 1000 K as example only, because each of the three planets have equilibrium temperatures above 1200 K.}
\label{radper_massrad}
\end{figure}

\begin{figure}[t!]
\centering
\includegraphics[width=0.5\textwidth]{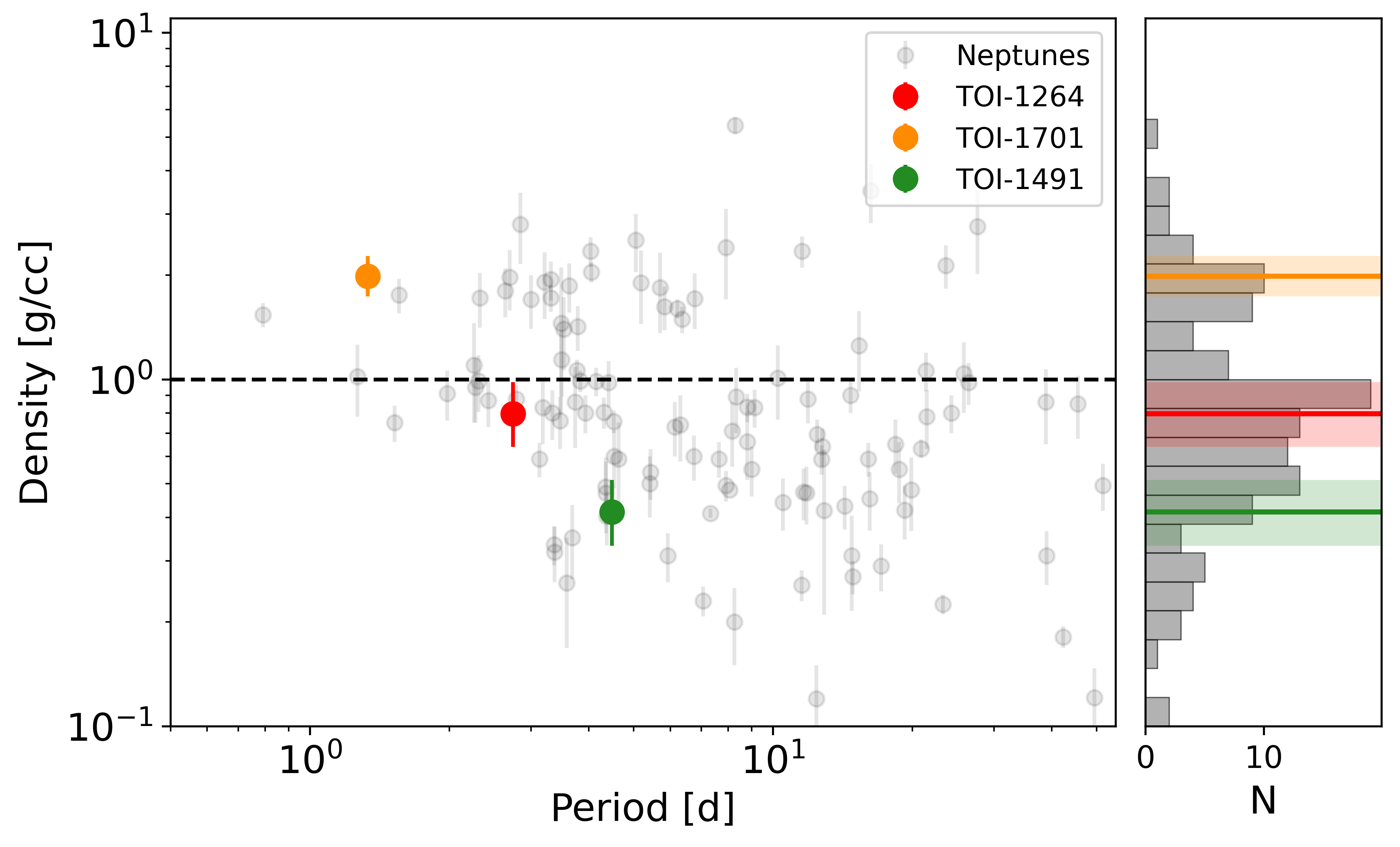}
\caption{All three planets fall within typical densities of the Neptune populations (only those with 4 $R_{\oplus} < R_p < 10 R_{\oplus}$.}
\label{densityplot}
\end{figure}

We find that TOI-1264~A~b and TOI-1701~A~b lie firmly in the Neptune desert, as defined by boundaries from \cite{Cui2026}, while TOI-1491~A~b lies at the edge of the desert, within the proposed ridge; see the top panel of Figure \ref{radper_massrad}. The three planets are all consistent with having extended hydrogen/helium envelopes, with the envelope mass fraction dependent on equilibrium temperature, see bottom panel of Figure \ref{radper_massrad}. Being so firmly in the desert and at higher density ($1.98^{+0.29}_{-0.25}$) see Figure \ref{densityplot}), TOI-1701~A~b may represent a former Jovian planet that underwent a partial atmospheric stripping.

\section{Discussion}
\label{Discussion}

\subsection{Possible High-Eccentricity Migration Scenario}
\label{hem_scen}

As one of the leading hypotheses for how the desert/ridge becomes populated invokes high eccentricity migration (HEM) spurred by a massive companion, we explore the ability of the imaged companions to be the driver of HEM. 

To test the possibility of HEM, we explore both the Kozai-Lidov (KL) oscillation \citep{Kozai1962,Lidov1962,Naoz2016} and general relativistic (GR) precession timescales. If the former plays out at least 3 times faster than the latter, then HEM is a plausible mechanism for the migration \citep{Fabrycky2007}. We rearrange Equation 22 in \citet{Fabrycky2007} (GR) with
Equation 7 in \citet{Kiseleva1998} (KL) to solve for the minimum semi-major axis at which point KL oscillations are suppressed by GR precession:

\begin{equation}
a_{\rm p, critical} = \left[ \frac{1}{\beta}\,
\frac{2\, G\, \left(M_\star + M_p\right)^{2}\, a_{\rm out}^{3}\, \left(1 - e_{\rm out}^{2}\right)^{3/2}}
{\pi\, c^{2}\, m_{\rm out}\, \left(1 - e_p^{2}\right)} \right]^{1/4}
\end{equation}

\noindent where $M_\star$ is the host star's mass, $M_p$ and $e_p$ are the planet's mass and eccentricity, and variables with the subscript ``out'' are parameters of the outer body driving the migration, in our case the secondary stars. The $\beta$ is the desired ratio of the two timescales, in our case we set it to 3.

We use the median values for planet and host star masses, and assume zero eccentricity for both the planet and companion. For the companion's mass, we use the estimated stellar mass for the type as listed in \citet{MamajekPecaut} and for separation we use its semi-major axis as modeled from the high contrast imaging separation and parallax angle: TOI-1264~B = 0.83 $M_{\odot}$ at 266.8 au, TOI-1491~B = 0.40 $M_{\odot}$ at 152.5 au, and TOI-1701~B = 0.078 $M_{\odot}$ at 273.8 au. We find each system has a similar $a_{\rm p, critical}$ value: 0.46, 0.38, and 0.80 au for TOI-1264~A~b, TOI-1491~A~b, and TOI-1701~A~b, respectively. These are each well inside the estimated snow line for these host stars of 1.9, 3.1 and 1.5 au for TOI-1264~A, TOI-1491~A, and TOI-1701~A, respectively \citep{IdaLin2005}. Together, this means that the conditions for forming these planets beyond the snowline and then for the secondaries to drive HEM are plausible in each system, under the additional assumption that the initial mutual inclination between the planet's orbit and the secondary's orbit exceed the critical $39.2^{\circ}$ required to initiate the mechanism \citep{Kozai1962, Naoz2016}. While it is difficult to measure these mutual inclinations, there is evidence that the binary companions to hot Jupiters are sufficiently misaligned \citep{Morgan2026, Shariat2026}.

\subsection{Connection to Gaia DR4}
\label{gdr4}

If Neptunes are driven into the desert/ridge by HEM, then we would expect this population of planets to have a high rate of massive companions which could have set off the migration. In cutting the Exoplanet Archive (\citet{Christiansen2025}, access date 2026-Oct-28) to include only Neptune planets ($R_p$ between 4.5 and 8.5 \rearth ) within the desert/ridge ($P<6$~d), we investigate the 92 systems and explore the current census of their stellar companions.

First, we then cross-matched and queried the catalog from \citet{elbadry2021} to determine binarity of these stars finding 11 stars with known companions, each with chance alignment below R $<$ 0.1: NGTS-14 A, TOI-762 A, TOI-2374, TOI-3984 A, TOI-5628 A, TOI-6038 A, Kepler-553, TOI-1036, TOI-1248, TOI-1883, and TOI-5599. It is noteworthy that the latter five of these are listed as single stars in the NASA Exoplanet Archive. Then, in a query of the \textit{Gaia} archive, we find that 3 stars have RUWE values above 1.4, which indicates a potential companion: HATS-37 A, HATS-12, and Kepler-1314, with the latter two listed as single stars in the NASA Exoplanet Archive. Lastly, we queried ExoFOP for any comments on reported high contrast images of close in binaries. This yielded 9 new stars, K2-45, Kepler-495, Kepler-497, Kepler-502, Kepler-720, Kepler-957, Kepler-1984, TOI-1288, and TOI-5126. It also yielded 5 stars that were already caught by the two earlier tests: Kepler-553, TOI-1036, TOI-1883, TOI-5599, and Kepler-1314. While not all of these 24 systems will be confirmed to have bound companions, this sets a biased upper limit on the number known binaries in this heterogeneous sample of desert/ridge systems. Adding the three stars highlighted in this work, there are 27 of 95 systems ($\sim$28\%) with at least evidence pointing towards a binary companion, though we emphasize that this is not a completeness-corrected rate. 

Given the primary hypothesis for the present-day orbits of hot Neptunes is dependent on migration induced by a massive companion, we might expect to find more companions in these systems. As a qualitative comparison, the binarity rate of field stars and of stars with known hot Jupiters is of order $\sim$50\% \citep{Raghavan2010, Ngo2016}. Together, this could be indicative of a very incomplete census of companions in hot Neptune systems stemming from observational biases and limitations. We found the imaged companions TOI-1491~B and TOI-1701~B to be M2.5 and M9.5 dwarfs, respectively. If these are indicative of the kinds of stellar companions that drive planet migrations, then our census of companions in hot Neptune systems is most likely woefully incomplete. These kinds of companions are in line with prior surveys of stellar companions to hot Jupiter systems \citep{Ngo2015, Piskorz2015}. These stars are difficult to detect in multiple methods: RV surveys generally do not have the baseline to detect the small accelerations from these stars and imaging surveys quickly lose contrast sensitivity to these stars with distance.  The method that is most amenable to detecting these kinds of late and dim companions is astrometry. The upcoming \textit{Gaia} DR4 will provide both the necessary baseline and sensitivity. With these data, a detailed completeness-corrected analysis of stellar companions to hot Neptune hosts will be possible. 

Additionally, stars are not the only bodies capable of inducing HEM: massive outer planets can similarly drive the mechanism. While determining the distant giant companion rate from refitting all available RV datasets is beyond the scope of this work, \textit{Gaia} DR4's time-series astrometry will enable a search for such planetary mass objects in a homogeneous manner. The investigation of planetary mass bodies driving HEM has been more extensively explored as it relates to the hot Jupiters. While identified as ``lonely'' with only $\sim1$\% to $\sim$12\% of hot Jupiters having a nearby companion \citep{Steffen2012, Hord2021, Ivshina2022, Wu2023, Sha2026} (though this could be sensitive to mutual inclination assumptions \citealt{Radzom2026}), these nearby planets would not have been the cause behind a HEM process. Instead, although hot Jupiters tend not to have close companions (periods within a few multiples of their orbital period), they do frequently have distant (many au) planetary companions \citep{Knutson2014, Bryan2016, Schlaufman2016, Zink2023}. 

While companion rates between inner small planets and outer giants have been performed, the literature debates the magnitude of an enhanced mutual occurrence and whether it correlates with metallicity \citep{Bryan2019, VanZandt2024, Bryan2024, VanZandt2025, Liu2026}. We might expect the hot Neptunes to similarly have a high rate of mutual occurrence with outer giants as do the hot Jupiters if the theory that HEM drives these planets inward is to stand up. With \textit{Gaia} DR4, a study of stellar and distant planetary companion rates of hot Neptunes would provide the strongest evidence for or against HEM as the driving mechanism of these planets.


\subsection{Prospects for Further Investigation}
\label{prospects}

Hot Neptunes are rare, and additional follow-up observations for these systems are valuable. Here we briefly discuss potential future observations and the insights they would provide. 

To evaluate these planets' suitability for atmospheric characterization, we first computed their Transmission Spectroscopy Metrics (TSMs) according to Equation 1 in \citet{Kempton2018}. All three planets have radii between 4 and 10 $R_{\oplus}$ so we applied the scale factor of 1.15 from \citet{Kempton2018}. Using the median values of the planet and stellar parameters from Tables \ref{tab:stellar} and \ref{tab:planet}, we report TSM values of 180 for TOI-1264~A~b, 137 for TOI-1491~A~b, and 72 for TOI-1701~A~b. Similarly, we computed the Emission Spectroscopy Metric (ESM) following Equation 4 from \citet{Kempton2018}, and find ESM values of 42.2 for TOI-1264~A~b, of 17.6 for TOI-1491~A~b, and of 32.3 for TOI-1701~A~b. 

These are relatively large TSM and ESM values that qualify the three Neptunes as suitable targets for both transmission and emission spectroscopy by JWST. They are also suitable targets for the upcoming Ariel mission, qualifying at least as Tier 1 targets if not Tier 2 \citep{Edwards2022}. Hot Neptunes with similar TSM and ESM values have been observed already by JWST including LTT 9779~b, GJ 3470~b, and TOI-849~b. In particular, LTT 9779~b and GJ 3470~b have been found to be highly metal-enriched, with $Z_\mathrm{atm}\gtrsim100\times$solar \citep{Beatty2024, Radica2024, Coulombe2025, Ashtari2026}. While high atmospheric metallicities might be expected for desert dwellers that experienced (perhaps catastrophic) envelope loss in the past \citep{Vissapragada2025, Hallatt2026, Weldon2026, Zanazzi2026}, a larger sample of Neptunes with atmospheric constraints is needed to quantitatively assess this possibility, and these three Neptunes could contribute to that sample. We note, however, that the presence of close companions will require careful experimental design for future atmospheric observations of these systems (for example, to minimize contamination from the secondaries in NIRISS/SOSS).

The obliquities of the host stars might provide insight into the planets' possible migration histories. It is noteworthy that TOI-1264~A and TOI-1491~A have only upper limits on $v\sin i$ (1.01 and 1.46 \kms with 2$\sigma$ confidence). The predicted macroturbulence for each star \citep{Lubin2026}, along with the instrumental profile, can account for essentially all of the broadening in the lines of these stars. While no rotation period information is available in the TESS lightcurves, these low \vsin values might indicate low stellar inclinations, i.e. we are viewing the stars as nearly pole on. If this is the case, it would imply a misalignment of $\sim$90$^{\circ}$ along the line of sight. This would be consistent with the possible HEM pathway which could have delivered these planets into misaligned orbits. That said, for older G/K dwarfs like these stars, it is reasonable to expect $\sim$month+ long rotation periods which would make these \vsin values consistent with even edge-on orientations.

The stellar obliquity ($\psi$) is most commonly measured as a sky-projected value ($\lambda$) via the Rossiter-McLaughlin (RM) effect \citep{Rossiter1924, McLaughlin1924}. The RV anomaly imposed by the planet covering different velocity fields on the star throughout transit is estimated by Equation 40 from \citet{Winn2010}. We estimate RM amplitudes for aligned configurations to be 3.0 \ms\, for TOI-1264~A~b and 2.7 \ms\, for TOI-1491~A~b using the 2$\sigma$ upper limits for \vsin, and then 3.3 \ms\, for TOI-1701~A~b using its median \vsin value. With these amplitudes, all three planets are amenable to RM obliquity measurements with the current suite of precision RV instruments. In all cases, such observations might be able to distinguish the aligned from the misaligned scenarios and lend credence to the possible HEM of these planets.

These systems are interesting targets for obliquity measurements because any primordial misalignment of the planets would be more likely to have been preserved. The Kraft Break \citep{Kraft1967} has been shown to be a dividing line in hot Jupiter obliquities, with a population of predominantly aligned systems below the break and a population of misaligned systems above \citep{Winn2010_HSHJHHO, Schlaufman2010}. This distinction may be related to the differences in stellar structure across the break, with cooler stars having convective outer envelopes that massive, close-in planets might be able to tidally re-align over time \citep{Winn2010_HSHJHHO, Attia2023} and therefore erase any earlier misalignment resulting from migrations. As the tidal realignment timescale scales both with separation and planet mass (see Equation 15 of \citet{Winn2005}) measuring longer period planets or smaller mass planets can effectively probe primordial obliquities. The former of these tests, that on the longer period ``warm'' Jupiters (dividing line at $\frac{a}{R_*} = 11$), found this population to be mainly aligned \citep{Rice2022}. The three systems highlighted here would make for excellent targets to expand the sample as for even conservative values of $Q_*$ $\sim$10$^6$, the dimensionless tidal quality factor, their tidal realignment lifetimes all exceed the age of the universe. 

\begin{figure}[t!]
\centering
\includegraphics[width=0.5\textwidth]{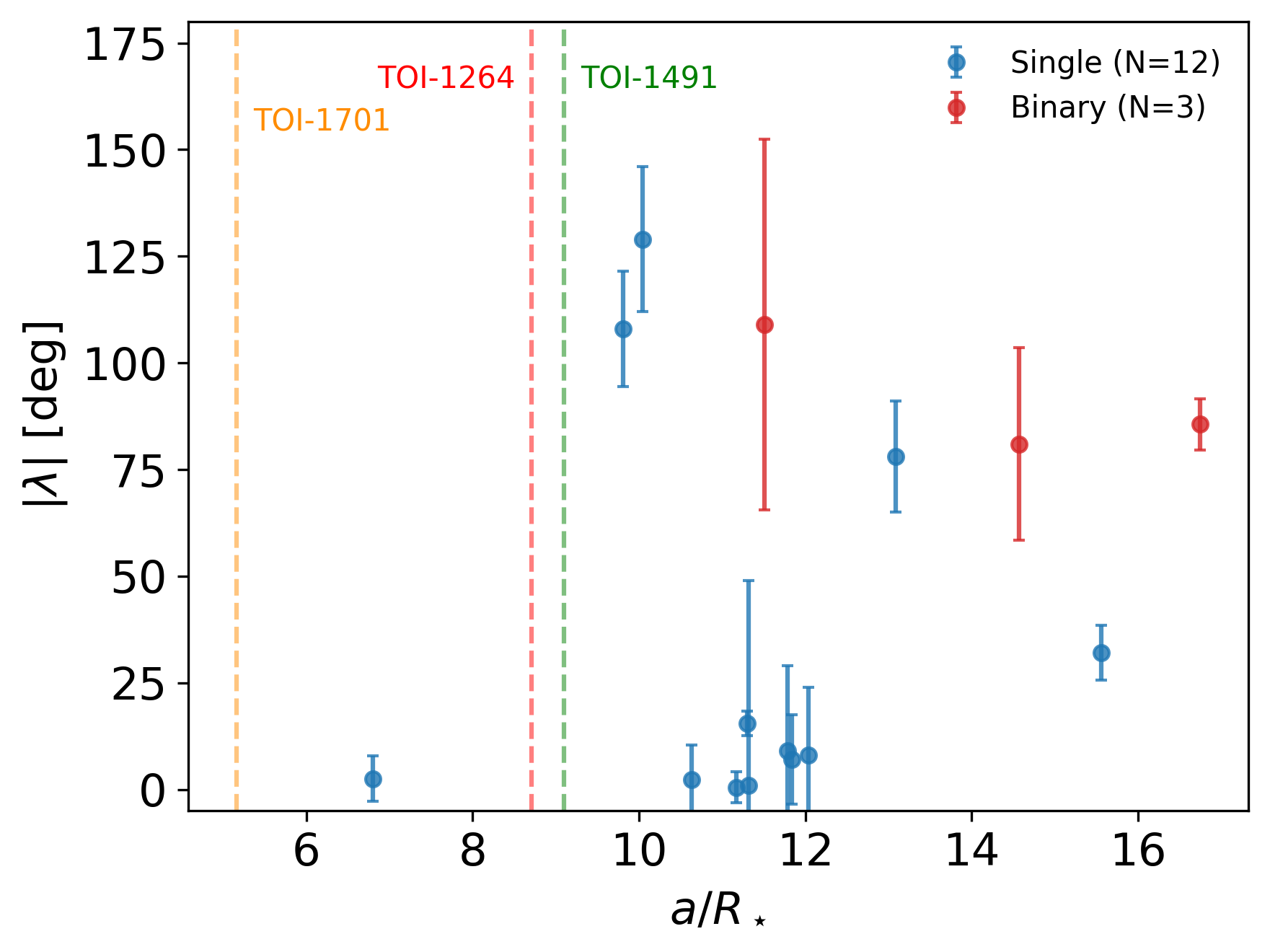}
\caption{Measured sky-projected obliquities against a/$R_*$ for all planets between 4-10 \rearth, P$<$6 days, and host stars with effective temperatures exceeding 4000 K. Only 3 of 15 have known binary companions. The locations of TOIs 1264~A~b, 1491~A~b, and 1701~A~b on this plot are indicated by the vertical lines. Obliquity measurements of these systems would expand the census of Neptune obliquities in systems with known binaries and of desert planets.}
\label{obliqs}
\end{figure}

Despite an expectation of misalignment in these hot Neptune systems as a result of migration, there are examples of such planets in the literature on aligned orbits. Of the 15 hot Neptunes ($4R_{\oplus} < R_p < 10 R_{\oplus}$, Period $<$ 6 days) around FGK stars (4000-6200 K) with RM measurements (\texttt{Exoplanet Archive}: \citet{Christiansen2025}; \texttt{TEPcat}: \citet{Southworth2011}, both access date 2026-10-28), seven have misaligned obliquities ($>$30$^{\circ}$) that are at least $2\sigma$ inconsistent with $0^{\circ}$: WASP-60~\citep{Mancini2018}, HATS-38~\citep{Espinoza-Retamal2024}, HAT-P-26~\citep{Luo2026}, TOI-181~\citep{Espinoza-Retamal2026}, TOI-2374~\citep{Yee2025}, WASP-139~\citep{Espinoza-Retamal2024}, and TOI-2195 A \citep{Weldon2026}. Of these, only the latter three are in a known binary system~\citep{elbadry2021}, see Figure \ref{obliqs}. Seven are consistent with $0^{\circ}$ within $1\sigma$, with none in known binaries: HAT-P-20~\citep{Esposito2017}, HD~149026~\citep{Biassoni2024}, TOI-1694~\citep{Handley2025}, TOI-2364~\citep{Tamburo2025}, TOI-4495~c~\citep{Wang2026}, TOI-5126~\citep{Radzom2024}, and WASP-156~\citep{Lafarga2026}. The remaining system, WASP-166~\citep{Doyle2022}, sits in between these cuts with $|{\lambda}|=15.5^{\circ}\pm2.9^{\circ}$ and also does not have a known binary companion. Adding the three systems highlighted in this work to the sample of obliquities would immediately provide insights into the role that a distant binary companion plays in the migration and evolution of these rare hot Neptune systems. 

\section{Conclusion}
\label{Conclusion}

In this work, we announce the confirmation of three desert/ridge Neptunes: TOI-1264~A~b, TOI-1491~A~b, and TOI-1701~A~b. We jointly model the photometry and RV data sets for each system to derive $>5\sigma$ masses for each planet. We find their densities are in line with expectation from the current census. Notably, TOI-1701~A~b resides firmly within the desert, has an elevated density, and therefore may be the stripped core of a once Jovian mass planet. With these precise masses, all three planets become amenable to atmospheric study with JWST; in particular TOI-1264~A~b has among the best TSMs of hot Neptunes making it a highly valuable future target. 

As these classes of planets are thought to form beyond the snow line and migrate inwards, it is of particular importance that all three systems have an imaged stellar companion. We find that some of the conditions necessary for the companion to be the driver of a HEM are met, the major remaining uncertainty being the mutual inclination between the planet's orbit and binary's orbit. Measurements of the spin-orbit angles of these systems might also reveal insights into their dynamical histories, lending support for or against a HEM path. In the coming era of precision time-series astrometry, these systems with their imaged companions may serve as benchmarks for investigations into the broader rate of binarity among desert/ridge planet hosts.

\section{Acknowledgments}
\label{Acknowledgements}


The HARPS-N project was funded by the Prodex Program of the Swiss Space Office (SSO), the Harvard University Origin of Life Initiative (HUOLI), the Scottish Universities Physics Alliance (SUPA), the University of Geneva, the Smithsonian Astrophysical Observatory (SAO), the Italian National Astrophysical Institute (INAF), University of St. Andrews, Queen’s University Belfast, and University of Edinburgh.

Based on observations made with the Italian Telescopio Nazionale Galileo (TNG) operated on the island of La Palma by the Fundación Galileo Galilei of the INAF (Istituto Nazionale di Astrofisica) at the Spanish Observatorio del Roque de los Muchachos of the Instituto de Astrofisica de Canarias.

Based on observations at NSF Kitt Peak National Observatory, NSF NOIRLab (NOIRLab Prop. ID 2023B-738235, PI: S. Yee and NOIRLab Prop. ID 2025B-611459, PI: S. Vissapragada), which is managed by the Association of Universities for Research in Astronomy (AURA) under a cooperative agreement with the U.S. National Science Foundation. The authors are honored to be permitted to conduct astronomical research on I'oligam Du’ag (Kitt Peak), a mountain with particular significance to the Tohono O’odham.

Some of the data presented in this paper were obtained from the Mikulski Archive for Space Telescopes (MAST). STScI is operated by the Association of Universities for Research in Astronomy, Inc., under NASA contract NAS5-26555. Support for MAST for non-HST data is provided by the NASA Office of Space Science via grant NNX13AC07G and by other grants and contracts. 

Some of the observations in the paper made use of the High-Resolution Imaging instrument ‘Alopeke. ‘Alopeke was funded by the NASA Exoplanet Exploration Program and built at the NASA Ames Research Center by Steve B. Howell, Nic Scott, Elliott P. Horch, and Emmett Quigley. ‘Alopeke was mounted on the Gemini North telescope of the international Gemini Observatory, a program of NSF’s OIR Lab, which is managed by the Association of Universities for Research in Astronomy (AURA) under a cooperative agreement with the National Science Foundation. on behalf of the Gemini partnership: the National Science Foundation (United States), National Research Council (Canada), Agencia Nacional de Investigación y Desarrollo (Chile), Ministerio de Ciencia, Tecnología e Innovación (Argentina), Ministério da Ciência, Tecnologia, Inovações e Comunicações (Brazil), and Korea Astronomy and Space Science Institute (Republic of Korea).

This work makes use of observations from the LCOGT network. Part of the LCOGT telescope time was granted by NOIRLab through the Mid-Scale Innovations Program (MSIP). MSIP is funded by NSF.

This article is based on observations made with the MuSCAT2 instrument, developed by ABC, at Telescopio Carlos Sánchez operated on the island of Tenerife by the IAC in the Spanish Observatorio del Teide. This paper is based on observations made with the MuSCAT3/4 instruments, developed by the Astrobiology Center (ABC) in Japan, the University of Tokyo, and Las Cumbres Observatory (LCOGT). MuSCAT3 was developed with financial support by JSPS KAKENHI (JP18H05439) and JST PRESTO (JPMJPR1775), and is located at the Faulkes Telescope North on Maui, HI (USA), operated by LCOGT. MuSCAT4 was developed with financial support provided by the Heising-Simons Foundation (grant 2022-3611), JST grant number JPMJCR1761, and the ABC in Japan, and is located at the Faulkes Telescope South at Siding Spring Observatory (Australia), operated by LCOGT. This work is partly supported by JSPS Grant-in-Aid for JSPS Fellows Grant Number JP25KJ1040, JSPS KAKENHI Grant Numbers JP26K00755, JP24H00017, JP25K24620, JP26H01402 and JP24K00689.

This work has made use of data from the European Space Agency (ESA) mission {\it Gaia} (\url{https://www.cosmos.esa.int/gaia}), processed by the {\it Gaia} Data Processing and Analysis Consortium (DPAC, \url{https://www.cosmos.esa.int/web/gaia/dpac/consortium}). Funding for the DPAC has been provided by national institutions, in particular the institutions participating in the {\it Gaia} Multilateral Agreement.

This research has made use of the Exoplanet Follow-up Observation Program (ExoFOP; DOI: 10.26134/ExoFOP5) website, which is operated by the California Institute of Technology, under contract with the National Aeronautics and Space Administration under the Exoplanet Exploration Program.

Funding for the TESS mission is provided by NASA's Science Mission Directorate. KAC acknowledges support from the TESS mission via subaward s3449 from MIT and NASA grants 80NSSC24K1889 and 80NSSC26K0081. EN acknowledges support from the TESS mission via NASA grants 80NSSC24K1889 and 80NSSC26K0081.

DRC acknowledges partial support from NASA Grant 18-2XRP18\_2-0007. This research has made use of the Exoplanet Follow-up Observation Program (ExoFOP; DOI: 10.26134/ExoFOP5) website, which is operated by the California Institute of Technology, under contract with the National Aeronautics and Space Administration under the Exoplanet Exploration Program. Based on observations obtained at the Hale Telescope, Palomar Observatory, as part of a collaborative agreement between the Caltech Optical Observatories and the Jet Propulsion Laboratory operated by Caltech for NASA. AM acknowledges a UK Science and Technology Facilities Council (STFC) small grant ST/Y002334/1 and funding from a UKRI Future Leader Fellowship, grant number MR/X033244/1. FPE would like to acknowledge the Swiss National Science Foundation (SNSF) for supporting research with HARPS-N through the SNSF grants nr. 140649, 152721, 166227, 184618 and 215190. The HARPS-N Instrument Project was partially funded through the Swiss ESA-PRODEX Programme. DAT acknowledges the support of the Science and Technology Facilities Council (STFC). F. M. acknowledges the financial support from the Agencia Estatal de Investigaci\'{o}n del Ministerio de Ciencia, Innovaci\'{o}n y Universidades (MCIU/AEI) through grant PID2023-152906NA-I00. X.D acknowledges the support from the Swiss National Science Foundation under the grant SPECTRE (No 200021-215200). L.N. acknowledges financial contribution from the INAF Large Grant 2023 ``EXODEMO''.

\bibliographystyle{aasjournalv7}
\bibliography{bib}

\appendix

\begin{table*}[h]
\centering
\caption{Priors used in the joint \texttt{allesfitter} fits.}
\label{tab:priors}
\begin{tabular}{lccc}
\hline\hline
Parameter & TOI-1264 & TOI-1491 & TOI-1701 \\
\hline
$R_b/R_\star$ & $\mathcal{U}(0.02578, 0.08592)$ & $\mathcal{U}(0.02179, 0.07265)$ & $\mathcal{U}(0.03434, 0.11446)$ \\
$(R_\star+R_b)/a_b$ & $\mathcal{U}(0.01, 0.5)$ & $\mathcal{U}(0.01, 0.5)$ & $\mathcal{U}(0.01, 0.5)$ \\
$\cos i_b$ & $\mathcal{U}(0, 1)$ & $\mathcal{U}(0, 1)$ & $\mathcal{U}(0, 1)$ \\
$T_{0;b}$ (BJD$_\mathrm{TDB}$) & $\mathcal{N}(2458684.617274, 6.4\times10^{-5})$ & $\mathcal{N}(2459873.7742, 0.0012)$ & $\mathcal{N}(2459937.38975, 0.00050)$ \\
$P_b$ (d) & $\mathcal{N}(2.74416773, 3.6\times10^{-7})$ & $\mathcal{N}(4.490267, 1.2\times10^{-5})$ & $\mathcal{N}(1.3341738, 4.9\times10^{-6})$ \\
$K_b$ (m\,s$^{-1}$) & $\mathcal{U}(0, 100)$ & $\mathcal{U}(0, 100)$ & $\mathcal{U}(0, 100)$ \\
$\sqrt{e_b}\cos\omega_b$ & fixed (0) & fixed (0) & fixed (0) \\
$\sqrt{e_b}\sin\omega_b$ & fixed (0) & fixed (0) & fixed (0) \\
\hline
\end{tabular}
\par\smallskip
\begin{minipage}{0.95\textwidth}\footnotesize
\textbf{Notes.} All quadratic limb-darkening coefficients ($q_1$, $q_2$) use $\mathcal{U}(0, 1)$ with the \textit{TESS} 30-min limb-darkening coefficients coupled to the 2-min values. All photometric white-noise terms ($\ln\sigma$, relative flux) use $\mathcal{U}(-10, -4)$. All RV jitter terms ($\ln\sigma_\mathrm{jit}$, km\,s$^{-1}$) use $\mathcal{U}(-12, -4)$. 
\end{minipage}
\end{table*}
\begin{table*}
\centering
\caption{Per-instrument limb darkening, jitter, and RV offsets from the joint \texttt{allesfitter} fits. Photometric jitter is in ppt; RV jitter and offsets are in m\,s$^{-1}$. Values are posterior medians with 68\% credible intervals.}
\label{tab:ld_jitter}
\begin{tabular}{lcccc}
\hline\hline
Instrument & $u_1$ & $u_2$ & Jitter & Offset \\
\hline
\multicolumn{5}{c}{\textit{TOI-1264}} \\
\hline
\multicolumn{5}{l}{\textit{Photometry}} \\
TESS & $0.063^{+0.083}_{-0.046}$ & $0.621^{+0.074}_{-0.104}$ & $1.5432^{+0.0038}_{-0.0039}$ & --- \\
DBO $V$ & $0.73^{+0.36}_{-0.38}$ & $0.13 \pm 0.37$ & $1.552^{+0.102}_{-0.089}$ & --- \\
GdP $z_s$ & $0.56^{+0.56}_{-0.38}$ & $-0.02^{+0.32}_{-0.39}$ & $3.93^{+0.28}_{-0.27}$ & --- \\
LCO-McD $z_s$ & $1.21^{+0.17}_{-0.20}$ & $-0.50^{+0.22}_{-0.14}$ & $1.461^{+0.071}_{-0.065}$ & --- \\
MuSCAT2 $g$ & $1.29^{+0.12}_{-0.14}$ & $-0.570^{+0.154}_{-0.099}$ & $0.974^{+0.051}_{-0.048}$ & --- \\
MuSCAT2 $i$ & $1.15^{+0.15}_{-0.21}$ & $-0.44^{+0.26}_{-0.16}$ & $0.981^{+0.054}_{-0.048}$ & --- \\
MuSCAT2 $r$ & $0.22^{+0.21}_{-0.15}$ & $0.15^{+0.22}_{-0.23}$ & $1.007^{+0.054}_{-0.049}$ & --- \\
MuSCAT2 $z$ & $0.87^{+0.22}_{-0.29}$ & $-0.20^{+0.36}_{-0.26}$ & $0.900^{+0.049}_{-0.045}$ & --- \\
OAA $I_c$ & $1.26^{+0.21}_{-0.26}$ & $-0.44^{+0.29}_{-0.22}$ & $1.977^{+0.089}_{-0.080}$ & --- \\
SUTO $R$ & $0.73^{+0.53}_{-0.48}$ & $0.10^{+0.48}_{-0.52}$ & $3.96^{+0.24}_{-0.22}$ & --- \\
WST $r'$ & $0.52^{+0.44}_{-0.35}$ & $0.08^{+0.32}_{-0.37}$ & $1.78^{+0.16}_{-0.14}$ & --- \\
\multicolumn{5}{l}{\textit{Radial velocities}} \\
HARPS-N & --- & --- & $7.0^{+3.6}_{-2.6}$ & $-30658.5^{+2.9}_{-3.1}$ \\
HIRES & --- & --- & $11.4^{+3.9}_{-3.4}$ & $0.3^{+6.3}_{-5.9}$ \\
NEID & --- & --- & $6.3^{+3.7}_{-6.0}$ & $-30617.5^{+2.4}_{-2.7}$ \\
\hline
\multicolumn{5}{c}{\textit{TOI-1491}} \\
\hline
\multicolumn{5}{l}{\textit{Photometry}} \\
TESS & $0.49^{+0.25}_{-0.26}$ & $0.20^{+0.34}_{-0.33}$ & $1.211 \pm 0.017$ & --- \\
TESS 30-min & --- & --- & $0.318^{+0.027}_{-0.024}$ & --- \\
LCO-Teid $z_s$ & $0.15^{+0.20}_{-0.11}$ & $0.37^{+0.25}_{-0.28}$ & $1.015^{+0.047}_{-0.044}$ & --- \\
MuSCAT2 $g$ & $0.72^{+0.24}_{-0.27}$ & $0.21 \pm 0.29$ & $1.403 \pm 0.024$ & --- \\
MuSCAT2 $i$ & $0.54^{+0.21}_{-0.25}$ & $-0.10^{+0.32}_{-0.20}$ & $1.361^{+0.025}_{-0.023}$ & --- \\
MuSCAT2 $r$ & $0.39^{+0.29}_{-0.25}$ & $0.33^{+0.31}_{-0.38}$ & $1.358^{+0.025}_{-0.024}$ & --- \\
MuSCAT2 $z$ & $0.21^{+0.18}_{-0.14}$ & $-0.01^{+0.15}_{-0.13}$ & $1.671 \pm 0.029$ & --- \\
\multicolumn{5}{l}{\textit{Radial velocities}} \\
HARPS-N & --- & --- & $0.17^{+1.14}_{-0.15}$ & $-20449.5 \pm 1.2$ \\
NEID & --- & --- & $0.25^{+1.62}_{-0.23}$ & $-20554.61^{+0.96}_{-0.98}$ \\
\hline
\multicolumn{5}{c}{\textit{TOI-1701}} \\
\hline
\multicolumn{5}{l}{\textit{Photometry}} \\
TESS & $1.342^{+0.090}_{-0.109}$ & $-0.621^{+0.103}_{-0.069}$ & $1.702 \pm 0.013$ & --- \\
TESS 30-min & --- & --- & $0.480^{+0.019}_{-0.018}$ & --- \\
DBO $V$ & $0.22^{+0.28}_{-0.16}$ & $0.18^{+0.31}_{-0.21}$ & $2.23^{+0.14}_{-0.13}$ & --- \\
GMU $R$ & $0.18^{+0.20}_{-0.12}$ & $0.02^{+0.21}_{-0.12}$ & $3.67^{+0.16}_{-0.15}$ & --- \\
LCO-HAL $g'$ & $0.27^{+0.22}_{-0.18}$ & $0.08^{+0.27}_{-0.20}$ & $1.613^{+0.039}_{-0.038}$ & --- \\
LCO-HAL $i'$ & $0.21^{+0.24}_{-0.15}$ & $0.55^{+0.23}_{-0.30}$ & $2.161 \pm 0.034$ & --- \\
LCO-HAL $r'$ & $0.18^{+0.18}_{-0.12}$ & $0.35^{+0.23}_{-0.24}$ & $2.060 \pm 0.032$ & --- \\
LCO-HAL $z_s$ & $0.33^{+0.27}_{-0.22}$ & $0.13^{+0.34}_{-0.29}$ & $2.451^{+0.034}_{-0.031}$ & --- \\
LCO-McD $g'$ & $1.72^{+0.15}_{-0.23}$ & $-0.77^{+0.22}_{-0.13}$ & $1.275^{+0.092}_{-0.081}$ & --- \\
LCO-McD $I$ & $1.33^{+0.31}_{-0.39}$ & $-0.45^{+0.38}_{-0.29}$ & $1.274^{+0.094}_{-0.083}$ & --- \\
LCO-McD $z_s$ & $0.62^{+0.42}_{-0.37}$ & $0.19^{+0.40}_{-0.42}$ & $1.613^{+0.079}_{-0.073}$ & --- \\
MuSCAT $g$ & $0.81^{+0.29}_{-0.33}$ & $-0.03^{+0.39}_{-0.35}$ & $1.171^{+0.042}_{-0.040}$ & --- \\
MuSCAT $r$ & $1.44^{+0.10}_{-0.12}$ & $-0.653^{+0.126}_{-0.085}$ & $1.096^{+0.031}_{-0.029}$ & --- \\
MuSCAT $z$ & $1.01^{+0.19}_{-0.23}$ & $-0.37^{+0.24}_{-0.16}$ & $1.449^{+0.044}_{-0.041}$ & --- \\
\multicolumn{5}{l}{\textit{Radial velocities}} \\
HARPS-N & --- & --- & $0.14^{+1.12}_{-0.13}$ & --- \\
\hline
\end{tabular}
\end{table*}

\begin{figure*}[t]
\centering
\small
\setlength{\tabcolsep}{3pt}
\renewcommand{\arraystretch}{1.1}

\begin{tabular}{@{}c@{\hspace{0.5em}}ccc@{}}
 & \textbf{TOI-1264} & \textbf{TOI-1491} & \textbf{TOI-1701} \\[0.35em]

\rotatebox{90}{\textbf{PHARO $H$-cont}} &
\includegraphics[width=0.30\textwidth,height=1.75in,keepaspectratio]{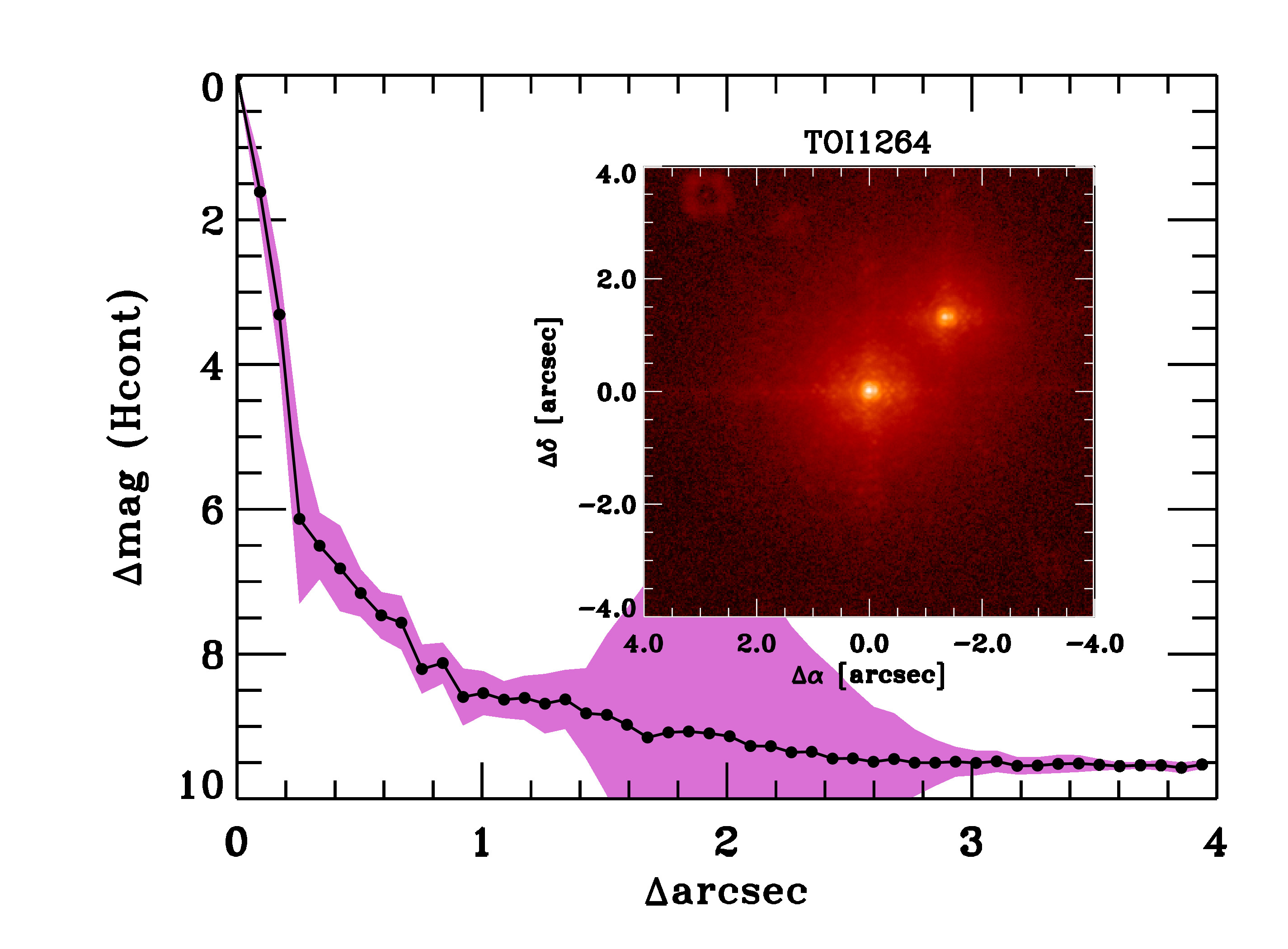} &
\includegraphics[width=0.30\textwidth,height=1.75in,keepaspectratio]{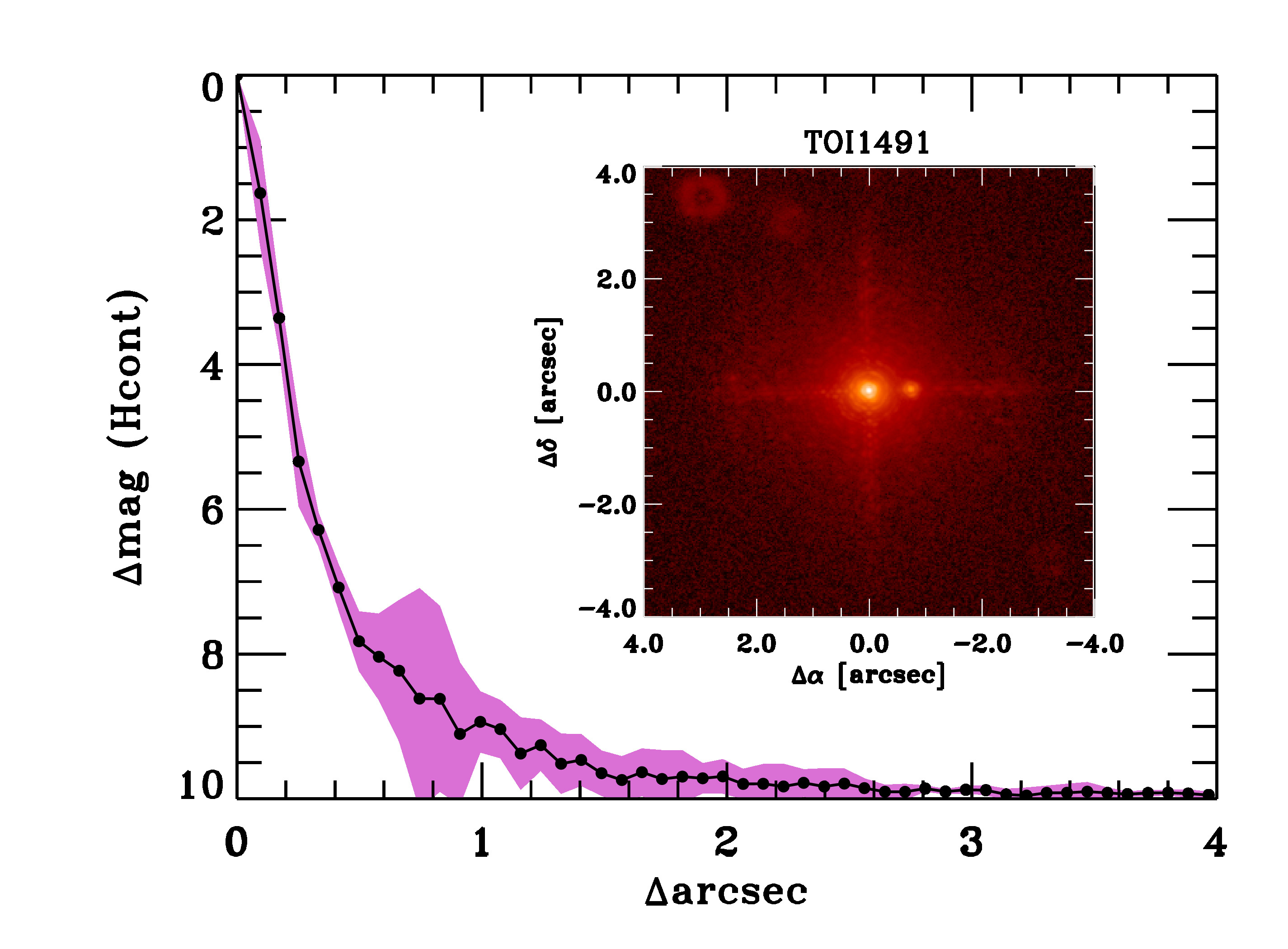} &
\includegraphics[width=0.30\textwidth,height=1.75in,keepaspectratio]{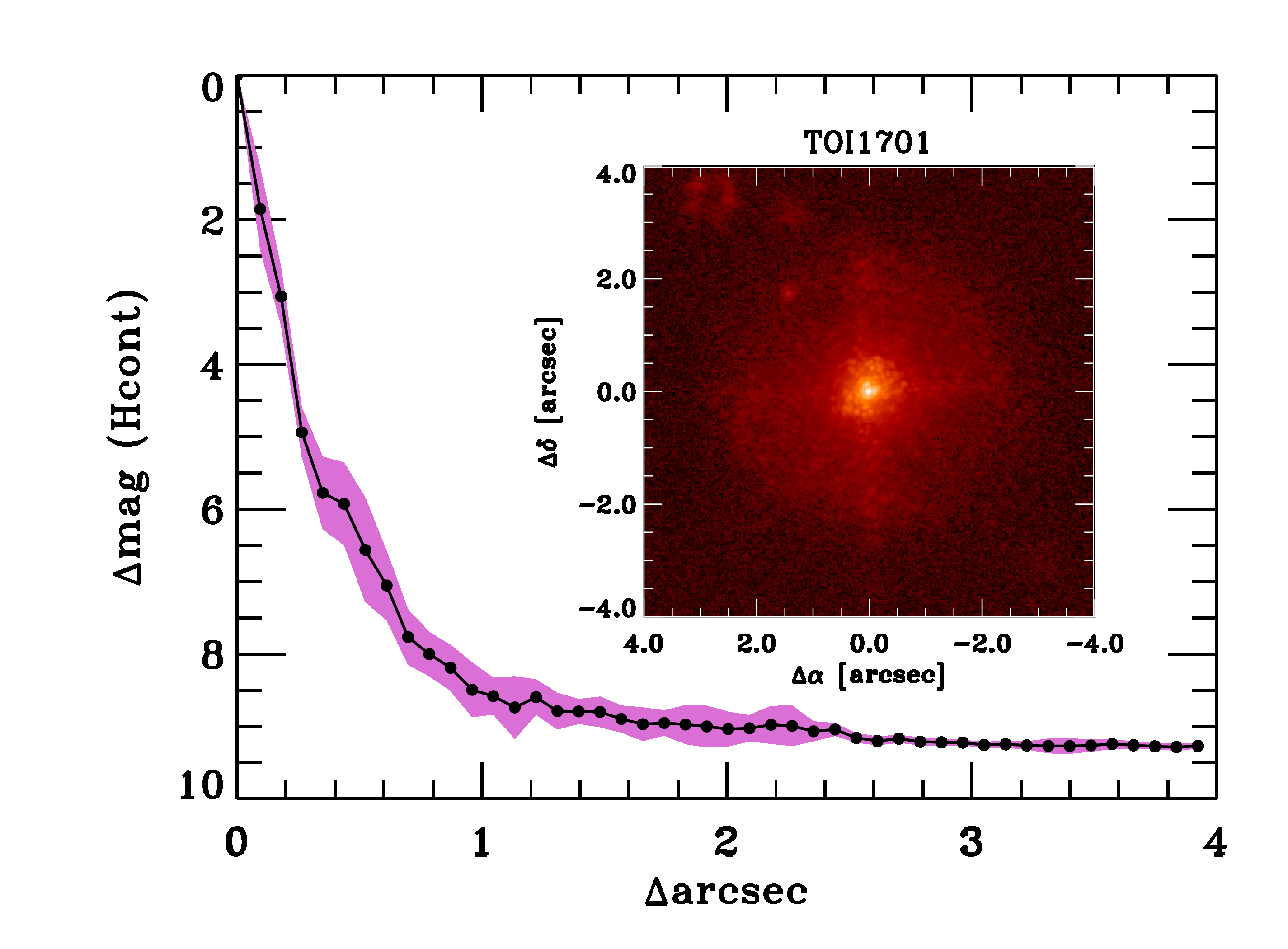} \\[0.45em]

\rotatebox{90}{\textbf{ShARCS $K_s$}} &
\includegraphics[width=0.30\textwidth,height=1.75in,keepaspectratio]{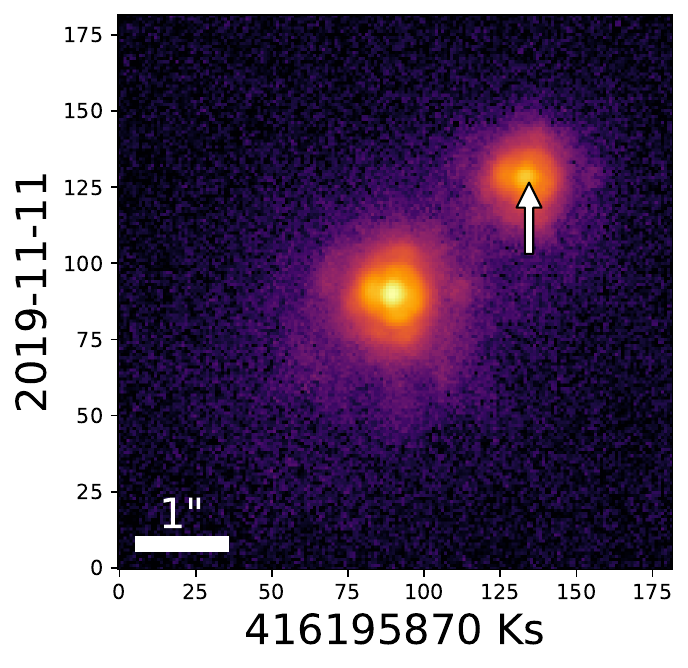} &
&
\includegraphics[width=0.30\textwidth,height=1.75in,keepaspectratio]{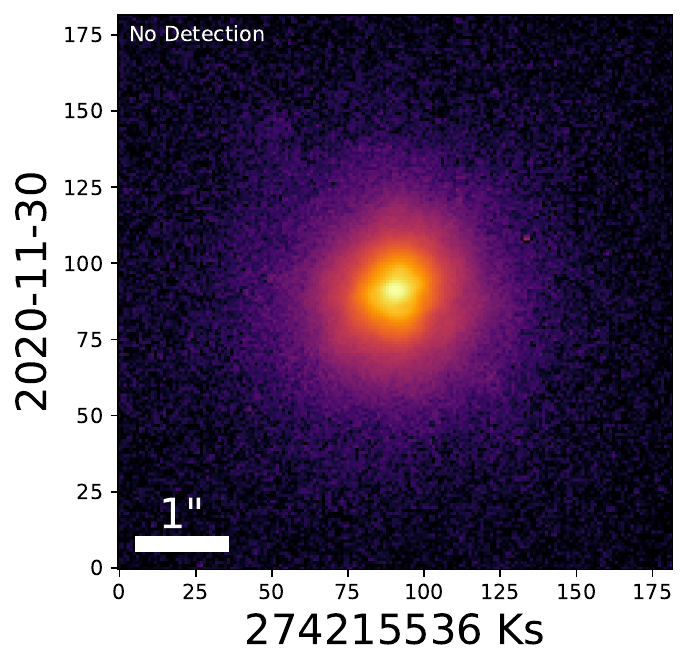} \\[0.45em]

\rotatebox{90}{\textbf{NESSI}} &
\includegraphics[width=0.30\textwidth,height=1.75in,keepaspectratio]{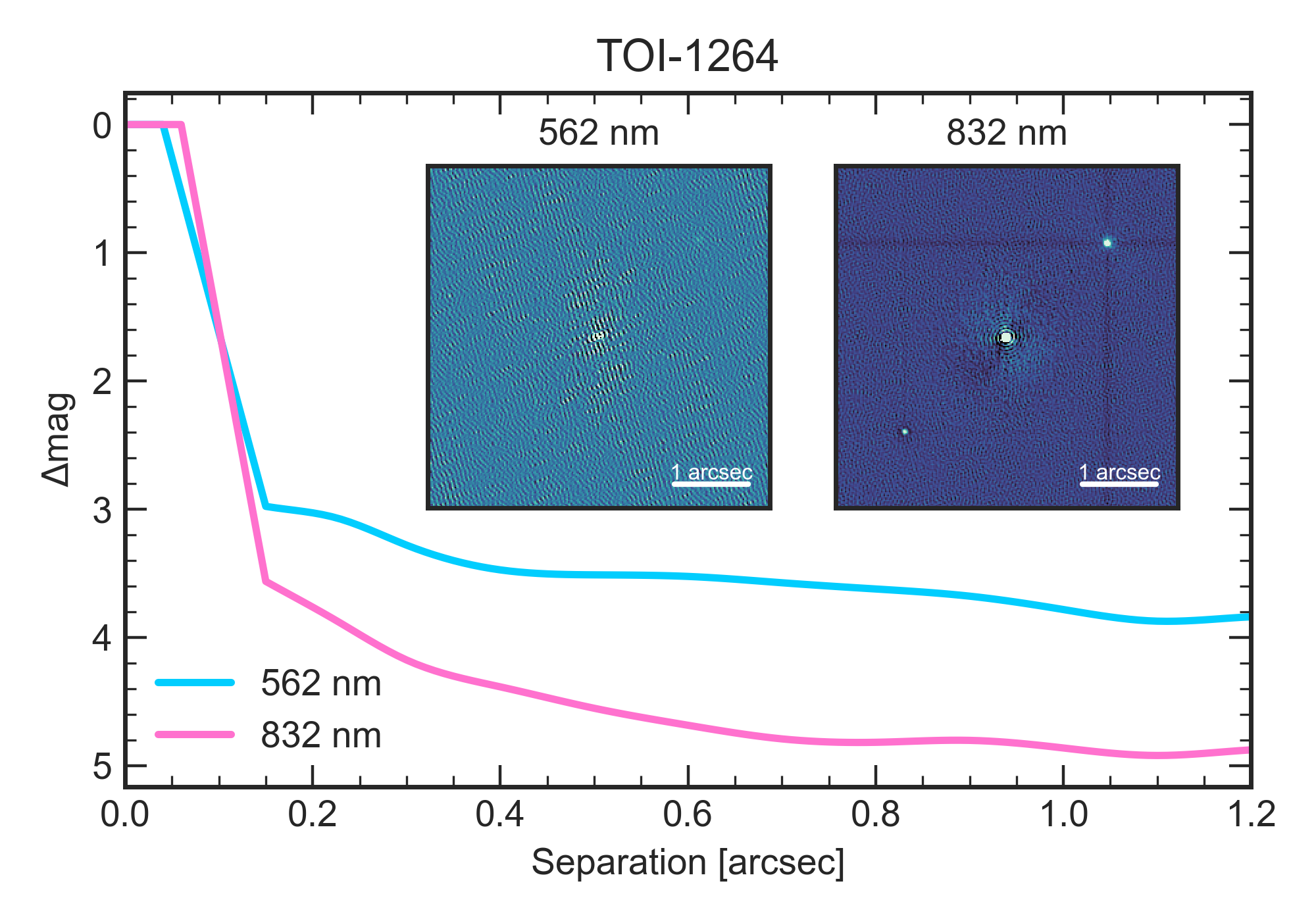} &
&
\includegraphics[width=0.30\textwidth,height=1.75in,keepaspectratio]{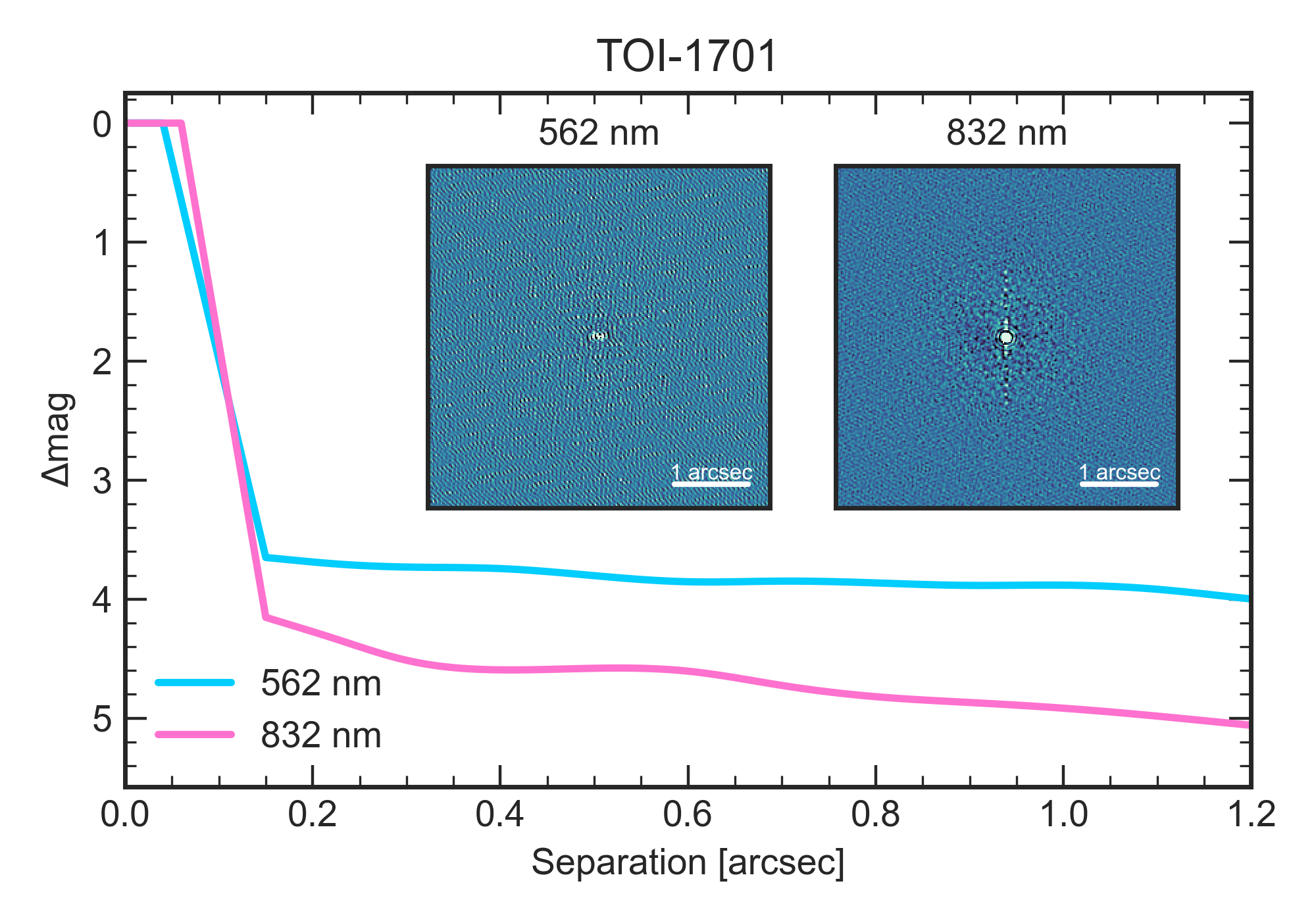} \\[0.45em]

\rotatebox{90}{\textbf{'Alopeke}} &
&
\includegraphics[width=0.30\textwidth,height=1.75in,keepaspectratio]{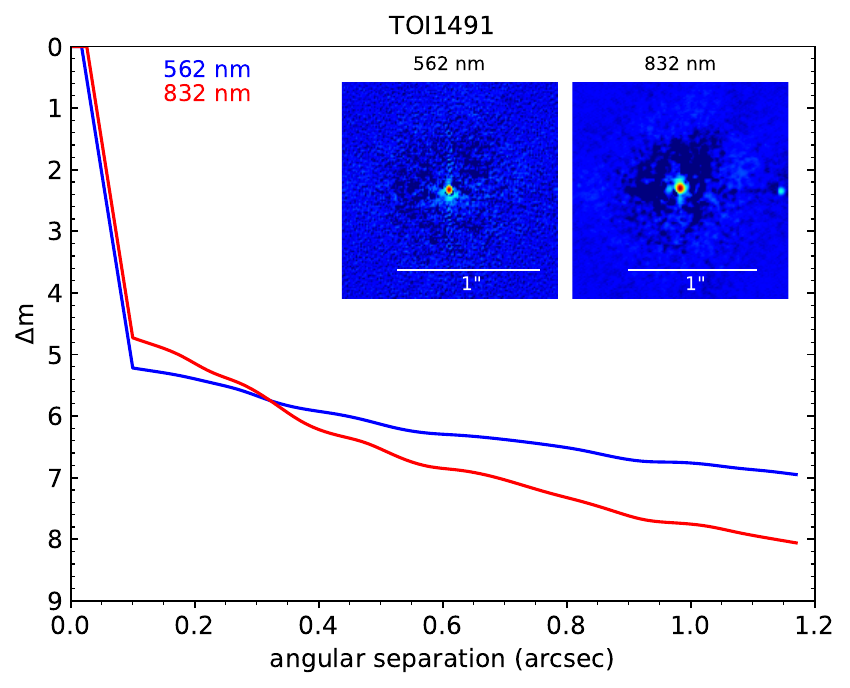} &
\includegraphics[width=0.30\textwidth,height=1.75in,keepaspectratio]{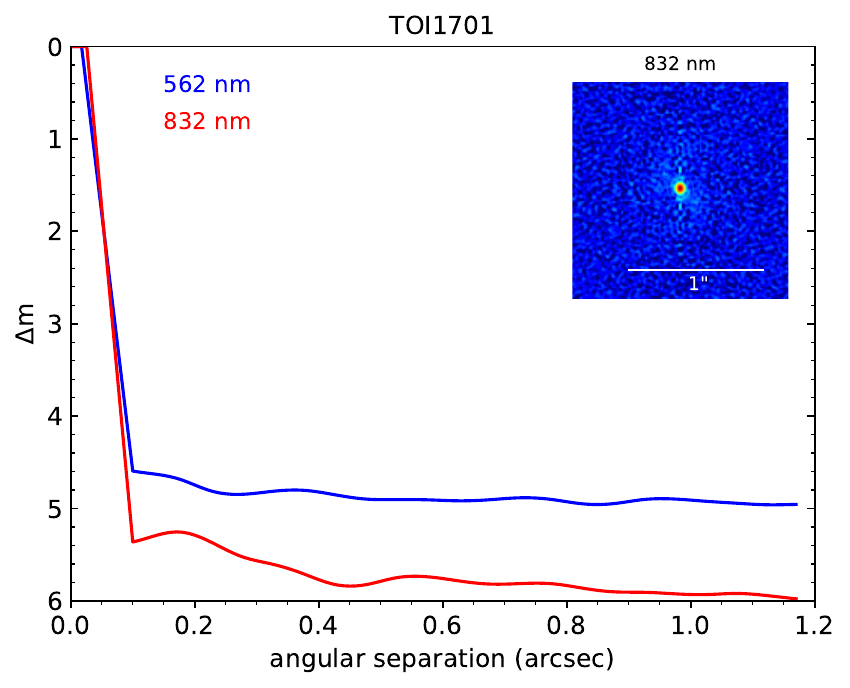} \\[0.45em]

\rotatebox{90}{\textbf{SAI}} &
&
\includegraphics[width=0.30\textwidth,height=1.75in,keepaspectratio]{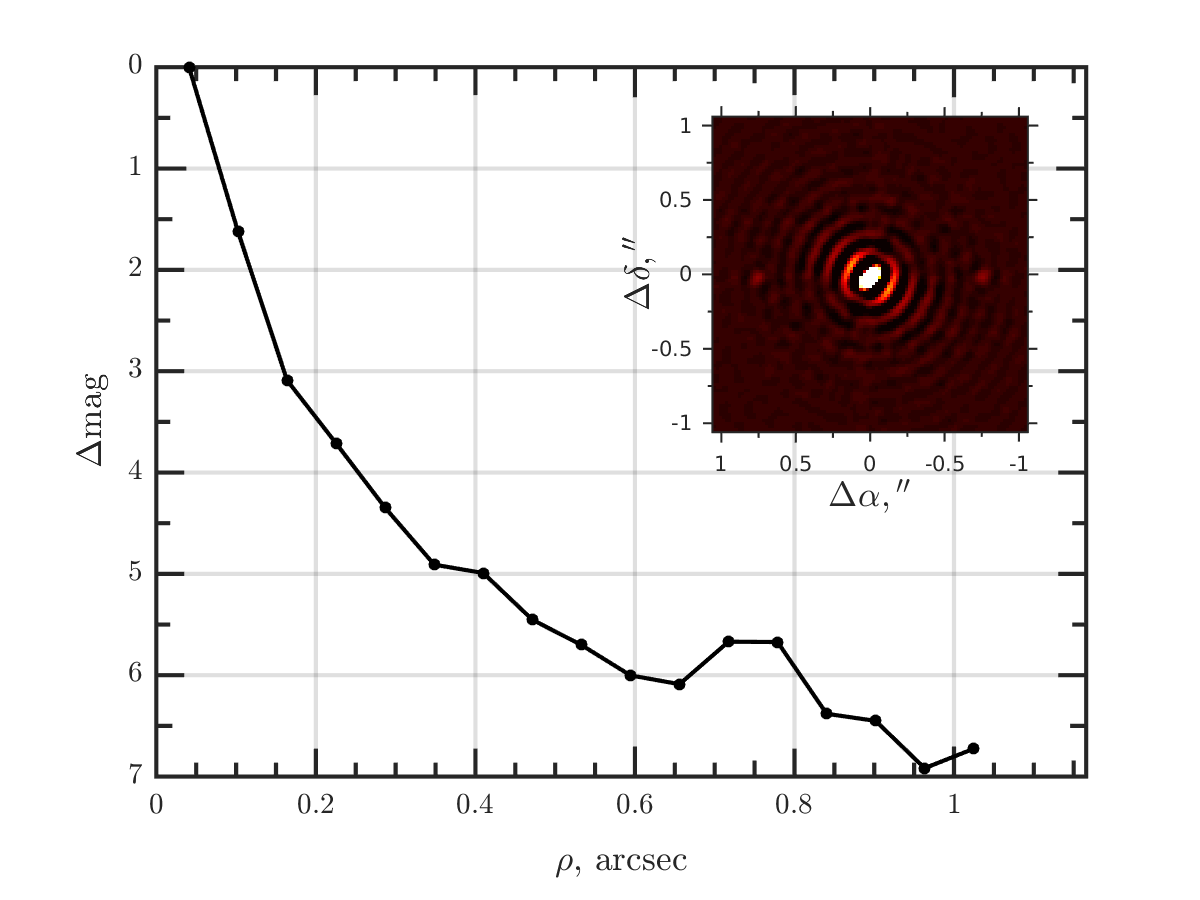} &
\includegraphics[width=0.30\textwidth,height=1.75in,keepaspectratio]{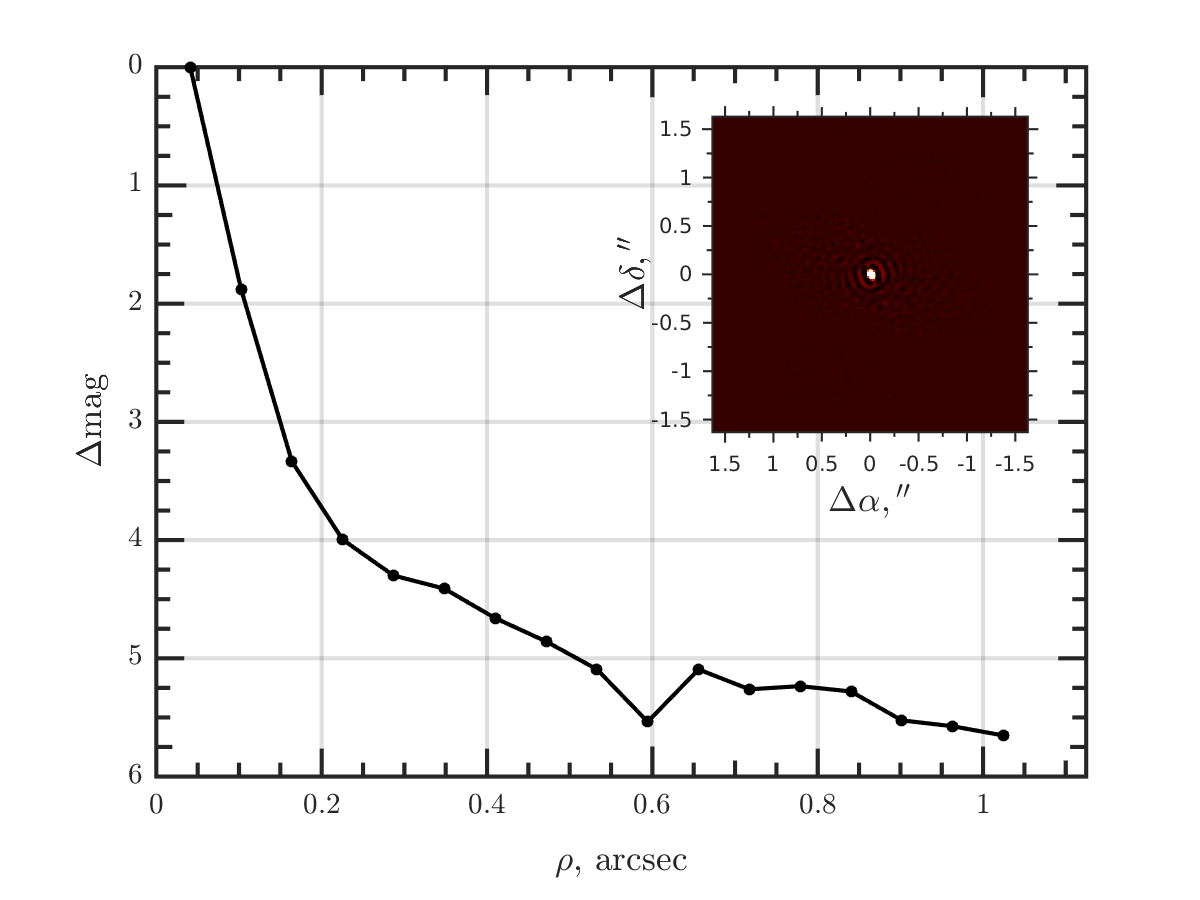} \\

\end{tabular}

\caption{Additional high-contrast imaging of our targets. Empty cells indicate that the instrument did not observe that star. Not all images capture the companion, either due to the companion's faintness or the limited FOV.}
\label{imagegrid}
\end{figure*}

\begingroup
\scriptsize
\setlength{\tabcolsep}{3pt}
\renewcommand{\arraystretch}{0.9}

\begin{table*}
\centering
\caption{Radial velocities for TOI-1264 A, TOI-1491 A, and TOI-1701 A. RVs are in $\mathrm{m\,s^{-1}}$. All NEID RVs are from the 2024--2026 NEID instrumental epoch.}\label{tab:rv_all}

\begin{minipage}[t]{0.48\textwidth}
\centering
\begin{tabular}{cccc}
\hline\hline
\multicolumn{4}{c}{TOI-1264} \\
\hline
BJD & RV & $e_{\mathrm{RV}}$ & Inst \\
\hline
2458918.117138 & -1.7679 & 0.8033 & HIRES \\
2458919.140918 & -4.1318 & 0.5421 & HIRES \\
2460218.737532 & -30626.9987 & 5.2722 & NEID \\
2460222.802095 & -30608.3188 & 3.9019 & NEID \\
2460227.716755 & -30639.6407 & 4.0105 & NEID \\
2460236.724289 & -30610.7882 & 5.4619 & NEID \\
2460240.742105 & -30639.6200 & 5.0771 & NEID \\
2460250.692060 & -30598.0990 & 3.9325 & NEID \\
2460585.462911 & -30652.8734 & 5.0602 & HARPS-N \\
2460592.358308 & -30680.7104 & 3.1665 & HARPS-N \\
2460595.352541 & -30681.5958 & 2.8826 & HARPS-N \\
2460607.403230 & -30626.0941 & 2.9861 & HARPS-N \\
2460607.680775 & -30580.2107 & 3.2931 & NEID \\
2460612.428749 & -30656.0431 & 4.0956 & HARPS-N \\
2460616.341611 & -30649.7253 & 3.3621 & HARPS-N \\
2461227.934330 & 10.0400 & 0.8397 & HIRES \\
\hline
\end{tabular}
\end{minipage}
\hfill
\begin{minipage}[t]{0.48\textwidth}
\centering
\begin{tabular}{cccc}
\hline\hline
\multicolumn{4}{c}{TOI-1491} \\
\hline
BJD & RV & $e_{\mathrm{RV}}$ & Inst \\
\hline
2460619.572012 & -20455.7366 & 1.9265 & HARPS-N \\
2460626.529939 & -20441.4653 & 3.4494 & HARPS-N \\
2460671.460186 & -20440.6069 & 2.2518 & HARPS-N \\
2460691.428215 & -20455.5113 & 2.7988 & HARPS-N \\
2460702.405248 & -20447.7714 & 6.1103 & HARPS-N \\
2460948.911074 & -20552.9220 & 3.0734 & NEID \\
2460951.848345 & -20561.9695 & 2.5605 & NEID \\
2460952.878955 & -20562.8053 & 3.2576 & NEID \\
2460954.895878 & -20552.5755 & 3.4496 & NEID \\
2460955.835101 & -20554.2085 & 2.9098 & NEID \\
2460977.930237 & -20550.9102 & 4.2449 & NEID \\
2460979.805639 & -20562.3944 & 2.4118 & NEID \\
2460981.857469 & -20548.8422 & 3.2091 & NEID \\
2460982.813110 & -20553.1220 & 2.6200 & NEID \\
2460984.829856 & -20552.2415 & 2.5885 & NEID \\
\hline
\end{tabular}
\end{minipage}

\vspace{4em}

\begin{minipage}{\textwidth}
\centering
\begin{tabular}{cccc}
\hline\hline
\multicolumn{4}{c}{TOI-1701} \\
\hline
BJD & RV & $e_{\mathrm{RV}}$ & Inst \\
\hline
2460225.758834 & 36766.8272 & 2.0604 & HARPS-N \\
2460227.726149 & 36800.9267 & 1.8118 & HARPS-N \\
2460228.721310 & 36767.3814 & 1.5132 & HARPS-N \\
2460230.729612 & 36789.9175 & 9.4327 & HARPS-N \\
2460235.713966 & 36805.8045 & 5.8273 & HARPS-N \\
2460236.729870 & 36771.2827 & 1.9551 & HARPS-N \\
2460238.690691 & 36808.0315 & 2.3332 & HARPS-N \\
2460243.684346 & 36792.5974 & 2.9278 & HARPS-N \\
2460244.649286 & 36764.4660 & 2.1570 & HARPS-N \\
2460245.686706 & 36775.3779 & 1.6301 & HARPS-N \\
2460246.665879 & 36802.9027 & 2.1338 & HARPS-N \\
2460252.714497 & 36769.0938 & 2.0106 & HARPS-N \\
2460276.604732 & 36768.0983 & 1.8546 & HARPS-N \\
2460277.633660 & 36777.6181 & 1.9087 & HARPS-N \\
2460281.658201 & 36779.1154 & 2.8264 & HARPS-N \\
2460285.690383 & 36776.3933 & 4.3891 & HARPS-N \\
2460286.605766 & 36802.7031 & 3.6686 & HARPS-N \\
2460287.608532 & 36790.7371 & 3.8959 & HARPS-N \\
2460288.585114 & 36766.2622 & 1.7335 & HARPS-N \\
2460293.661201 & 36782.7504 & 2.0843 & HARPS-N \\
2460332.455954 & 36771.9417 & 3.9983 & HARPS-N \\
2460718.498866 & 36786.1805 & 3.4619 & HARPS-N \\
\hline
\end{tabular}
\end{minipage}

\end{table*}

\endgroup

\end{document}